\documentclass[11pt]{article}
\usepackage{fullpage}

\usepackage[utf8]{inputenc}
\usepackage{amsmath}
\usepackage{amsthm,amssymb}
\usepackage{nicefrac,amsfonts}
\usepackage{mathtools,leftindex,leftidx}
\usepackage{caption,subcaption}
\usepackage{algorithm}
\usepackage[noend]{algpseudocode}
\usepackage{epsfig,graphicx,graphics,color,tikz,tikz-cd,tcolorbox}
\usepackage{enumerate,enumitem}
\usepackage[sort,nocompress]{cite}
\usepackage{thm-restate}
\makeatletter
\@ifundefined{newcounteralias}{}{%
  \renewcommand\thmt@autorefsetup{%
    \@xa\def\csname\thmt@envname autorefname\@xa\endcsname\@xa{\thmt@thmname}%
  }%
}
\makeatother
\usepackage{xspace}
\usepackage{bbm}
\usepackage{hyperref}
\usepackage{mathrsfs}
\usepackage[capitalise,noabbrev]{cleveref}
\crefname{thm}{Theorem}{Theorems}
\usepackage{float}
\usepackage{booktabs}
\usepackage{tabularx}
\usepackage{array}
\definecolor{tableheader}{RGB}{226,232,240}
\definecolor{tablerow}{RGB}{248,250,252}
\hypersetup{
    colorlinks=true,       
    linkcolor=blue,        
    citecolor=magenta,         
    filecolor=magenta,     
    urlcolor=cyan,         
    linktoc=all
}
\usepackage{titling}

\algrenewcommand\algorithmicrequire{\textbf{Input:}}
\algrenewcommand\algorithmicensure{\textbf{Output:}}

\newlength{\bibitemsep}
\newlength{\bibparskip}
\let\oldthebibliography\thebibliography
\renewcommand\thebibliography[1]{%
  \oldthebibliography{#1}%
  \setlength{\parskip}{\bibitemsep}%
  \setlength{\itemsep}{\bibparskip}%
}

\makeatletter
\renewcommand{\paragraph}{%
  \@startsection{paragraph}{4}%
  {\z@}{1.6ex \@plus 1ex \@minus .2ex}{-0.5em}%
  {\normalfont\normalsize\bfseries}%
}
\makeatother

\newcommand*{\claimproofname}{Proof of claim.}
\newenvironment{claimproof}[1][\claimproofname]{\begin{proof}[#1]}{\end{proof}}

\makeatletter
\newcommand{\leqnomode}{\tagsleft@true}
\newcommand{\reqnomode}{\tagsleft@false}
\makeatother

\makeatletter
 \newcommand{\linkdest}[1]{\Hy@raisedlink{\hypertarget{#1}{}}}
\makeatother

\DeclareMathOperator{\spa}{span}

\allowdisplaybreaks[3]

\theoremstyle{plain}
\newtheorem{theorem}{Theorem}[section]
\newtheorem{definition}[theorem]{Definition}
\newtheorem{lemma}[theorem]{Lemma}
\newtheorem{corollary}[theorem]{Corollary}

\newtheorem{claim}[theorem]{Claim}

\theoremstyle{definition}
\newtheorem{remark}[theorem]{Remark}
\newtheorem{fact}{Fact}

\makeatletter
\AtBeginDocument{%

  \providecommand*{\theHALG@line}{}%
  \renewcommand*{\theHALG@line}{%
    \arabic{algorithm}.\arabic{ALG@line}}%
}
\makeatother

\newcommand{\rounddown}[1]{\left\lfloor#1\right\rfloor}
\newcommand{\roundup}[1]{\left\lceil#1\right\rceil}
\newcommand{\Z}{\mathbb{Z}}
\newcommand{\R}{\mathbb{R}}

\newcommand{\eps}{\varepsilon}

\newcommand{\cM}{\mathcal{M}}
\newcommand{\cN}{\mathcal{N}}
\newcommand{\cI}{\mathcal{I}}
\newcommand{\cH}{\mathcal{H}}

\newcommand{\bestname}{search sequence\xspace}

\let\oldchi\chi
\DeclareRobustCommand{\raisedchi}{{\mathpalette\irchi\relax}}
\newcommand{\irchi}[2]{\raisebox{\depth}{$#1\oldchi$}}
\let\chi\raisedchi

\def\final{0}  
\def\iflong{\iffalse}
\ifnum\final=0  
\newcommand{\kristof}[1]{{\color{red}[{\small \textbf{Kristóf:}  #1}]}}
\newcommand{\snote}[1]{{\color{blue}[{\small \textbf{Siyue:}  #1}]}}
\newcommand{\cnote}[1]{{\color{magenta}[{\small \textbf{Chandra:}  #1}]}}
\newcommand{\ravi}[1]{{\color{teal}[{\small \textbf{Ravi:}  #1}]}}

\else 
\newcommand{\kristof}[1]{}
\newcommand{\snote}[1]{}
\newcommand{\cnote}[1]{}
\newcommand{\ravi}[1]{}
\newcommand{\karthik}[1]{}
\fi

\title{Approximate Covering and Packing in Polymatroids}
\thanksmarkseries{alph}
\newcommand{\authornewrow}{%
  \end{tabular}\par\medskip
  \begin{tabular}[t]{c}%
}

\author{
Kristóf Bérczi\thanks{Department of Operations Research, ELTE Eötvös Loránd University, and HUN-REN Alfréd Rényi Institute of Mathematics, Budapest, Hungary. Email: \texttt{kristof.berczi@ttk.elte.hu}.}
\and
Karthekeyan Chandrasekaran\thanks{%
\protect\hypertarget{illinois-affiliation}{}%
Grainger College of Engineering, University of Illinois, Urbana-Champaign, USA. Email: \texttt{\{karthe,chekuri\}@illinois.edu}.}
\and
Chandra Chekuri\protect\hyperlink{illinois-affiliation}{\thanksmark{2}}
\authornewrow
Siyue Liu\thanks{%
\protect\hypertarget{illinois-affiliation}{}%
Carnegie Mellon University, Pittsburgh, USA. Email: \texttt{\{siyueliu,ravi\}@andrew.cmu.edu}.}
\and
R. Ravi\protect\hyperlink{illinois-affiliation}{\thanksmark{3}}
}
\date{}

\begin{document}

\maketitle
\thispagestyle{empty}


\begin{abstract}
Let $\mathcal{M}_1=(E,\mathcal{I}_1), \ldots, \mathcal{M}_d=(E,\mathcal{I}_d)$ be $d$ matroids over $E$. Aharoni, Berger, Guo, and Kotlar showed that $E$ can be covered with $(2d-1)\cdot \max_{i=1}^d \chi(\mathcal{M}_i)$ common independent sets via a non-constructive topological argument; here $\chi(\mathcal{M}_i)$ is the covering number for $\mathcal{M}_i$ and can be computed efficiently. Very recently, Arndt, Moseley, Pruhs, Swamy, and Zlatin obtained a polynomial-time algorithm that covers $E$ with at most $d(d-1)\cdot \max_i \chi(\mathcal{M}_i)$ common independent sets. In this paper we consider a strict generalization of this problem to covering the ground set $E$ of a $d$-polymatroid $f$ by independent sets of $f$. We give a constructive proof to find a cover with $(2d-1)\cdot\chi^\circ(f)$ independent sets via an exponential-time local search algorithm, where $\chi^\circ(f)$ is a lower bound on the covering number that we introduce. Further, we give a polynomial-time push-relabel algorithm that yields a covering with $(4d-2)\cdot\chi^\circ(f)$ independent sets. For packing in a $d$-polymatroid, we give a polynomial-time algorithm that outputs $\lfloor \kappa^\circ(f)/d\rfloor$ generators, where $\kappa^\circ(f)$ is an upper bound on the number of disjoint generators. This is the first approximation guarantee for this problem whose factor depends only on the largest singleton value, rather than on the rank of the polymatroid.

\end{abstract}
 \newpage
\pagenumbering{roman}
\tableofcontents
\newpage
\pagenumbering{arabic}
\setcounter{page}{1}

\section{Introduction}
\label{sec:intro}
Let $G=(V,E)$ be a graph. Nash-Williams gave a min-max theorem for covering the edges of $G$ with the fewest number of forests \cite{NashWilliams1964} and the covering number is also called arboricity of $G$. Tutte and Nash-Williams gave a min-max theorem for packing the maximum number of edge-disjoint spanning trees \cite{Tutte1961,NashWilliams1961} and the packing number is also called partition connectivity of $G$. 
These two results turn out to be special cases of corresponding covering and packing results in an arbitrary matroid $\cM=(E,\cI)$.  The matroid union theorem of Edmonds and Fulkerson~\cite{edmonds1965minimum,edmonds1965transversals} gives min--max characterizations and leads to polynomial-time algorithms for both problems.  More generally, given matroids $\cM_1=(E,\cI_1),\ldots,\cM_d=(E,\cI_d)$ on the same ground set, their union $\cM=(E,\cI)$ where $\cI=\{I_1\cup\dots\cup I_d\colon I_i\in\cI_i\ \text{for each}\ i\}$ is again a matroid. There is a formula for the rank function of $\cM$ via the rank functions of $\cM_1,\ldots, \cM_d$, and it can be evaluated efficiently given access to the individual matroid rank functions. The matroid union theorem and related algorithmic results have far-reaching implications and applications in discrete and combinatorial optimization, and beyond.

Given $d$ matroids $\cM_1=(E,\cI_1),\ldots,\cM_d=(E,\cI_d)$ on $E$, one can also consider their \emph{intersection} $(E, \cI = \cap_i \cI_i)$. Each set $I \in \cI$ is a common independent set of all the constituent matroids. Unlike the case of matroid union, $(E, \cI)$ is not always a matroid even when $d=2$. $\cI$ is still a down-closed family and one can ask covering and packing questions for $\cI$. In the covering problem, the goal is to find a minimum number of common independent sets needed to cover the ground set; we denote this \textit{covering number} by $\chi(\cM_1,\ldots,\cM_d)$. In the packing problem, the goal is to find a maximum number of disjoint common generators --- where generators are subsets that contain a base --- and we denote this \textit{packing number} by $\kappa(\cM_1,\ldots,\cM_d)$.  We give two well-known examples for $d=2$. The set of matchings in a bipartite graph $G=(V,E)$ are the common independent sets of the intersection of two partition matroids on $E$. Given a directed graph $G=(V,A)$, the set of branchings are common independent sets of the graphic matroid on the undirected graph induced by $G$ and a partition matroid. For these two special cases the covering and packing problems can be solved efficiently, however the problems are hard in general. 
B\'erczi and Schwarcz~\cite{berczi2021complexity} showed that deciding whether the common ground set of two matroids can be partitioned into two common bases requires an exponential number of independence-oracle queries and captures NP-complete special cases even when explicit representations of the matroids are given as inputs. Nevertheless, several long-standing conjectures, including Rota's basis conjecture~\cite{huang1994relations} and Woodall's conjecture~\cite{woodall1978menger}, arise as special cases of $d=2$. Motivated by these special cases, there has been a rich line of work seeking sufficient conditions and approximation guarantees for packing and covering problems over the intersection of multiple matroids.

Aharoni and Berger~\cite{aharoni2006intersection} bounded the covering number of the intersection of two matroids, which was later strengthened by Berger and Guo~\cite{berger2025coloring}. 
Aharoni, Berger, Guo, and Kotlar~\cite{aharoni2025coloring} bounded the covering number of the intersection of $d$ matroids by $(2d-1)$ times the maximum covering number of the constituent matroids. These results are based on topological methods and do not directly yield algorithms. The algorithmic side was developed only recently. Arndt, Moseley, Pruhs, Swamy, and Zlatin~\cite{arndt2026approximation} designed the first polynomial-time algorithm to find a $(d^2-d)$-approximate covering for the intersection of $d$ matroids. Thus, there remains a linear-vs-quadratic factor gap between existential and algorithmic approximate coverings for the intersection of $d$ matroids. 
We close this gap by giving a polynomial-time algorithm with an approximation factor that is linear in $d$.
For the packing problem, the only result previously known was given in~\cite{aharoni2006intersection}, showing $\kappa(\cM_1,\cM_2)\geq\lfloor\min\{\kappa(\cM_1),\kappa(\cM_2)\}/2\rfloor$ for the case of two matroids, again via topological methods.
We extend this result to arbitrary $d$ and make it algorithmic, obtaining a polynomial-time $O(d)$-approximation.

\paragraph{From matroids to polymatroids.} In this paper, initially motivated by other applications, we consider covering and packing in polymatroids. Polymatroids provide a more general setting capturing a wide variety of discrete structures beyond matroids.  A set function $f\colon2^E\rightarrow \Z_{\ge 0}$ is a polymatroid if it is non-decreasing, submodular, and satisfies $f(\emptyset)=0$.  It is a $d$-polymatroid if, in addition, $f(e)\leq d$ for every $e\in E$.  Matroid rank functions correspond to $1$-polymatroids. Hypergraph matching can be captured via polymatroids while graph matching can be captured via $2$-polymatroids. Matroid parity is also captured via $2$-polymatroids. Given $d$ matroids on $E$, the sum of their rank functions
is a $d$-polymatroid. We will later discuss how the
common independent sets of the intersection of $d$ loopless matroids are the independent sets of the $d$-polymatroid obtained by summing their rank functions. Thus, polymatroids provide a common framework for several seemingly unrelated problems. Furthermore, this viewpoint allows us to prove general results for polymatroids and then specialize them to concrete settings, leading to new bounds.

Covering and packing problems have indeed been explored in the general polymatroid setting: Aharoni, Berger, and Ziv~\cite{aharoni2012edge} considered covering via independent sets in $2$-polymatroids, while 
C\u{a}linescu, Chekuri, and Vondr\'{a}k~\cite{CCV09} studied packing generators in general polymatroids.

In this work, we study covering and packing problems for $d$-polymatroids. We defer the formal definition of these problems to Section~\ref{sec:ourresults}. 
For covering, we introduce a lower bound $\chi^\circ(f)$ and prove that the covering number is within an $O(d)$-factor of this lower bound, both existentially and algorithmically. For packing, C\u{a}linescu, Chekuri, and Vondr\'{a}k \cite{CCV09} introduced an upper bound $\kappa^{\circ}(f)$. We prove that the packing number is within an $O(d)$-factor of this upper bound algorithmically. 
Since sums of $d$ matroid rank functions are polymatroids, our results immediately give new tighter approximation results for covering and packing problems over the intersection of $d$ matroids. We discuss these applications and several more in Section~\ref{sec:applications}.

\subsection{Our results}
\label{sec:ourresults}

We begin with the formal definition of polymatroids and $d$-polymatroids. Let $f\colon 2^E\to \Z_{\ge 0}$ be a set function. The function $f$ is \emph{monotone non-decreasing} if $f(A)\ge f(B)$ for every $B\subseteq A\subseteq E$ and is \emph{submodular} if $f(A) + f(B)\ge f(A\cap B) + f(A\cup B)$ for every $A, B\subseteq E$. The function $f$ is a \emph{polymatroid} if it is integer-valued, monotone non-decreasing, submodular, and has $f(\emptyset)=0$. We write $f(e)\coloneqq f(\{e\})$ for all $e\in E$. 
For $A\subseteq E$ and $T\subseteq E$, let $f(A\,|\,T)\coloneqq f(A\cup T)-f(T)$. 
A polymatroid $f\colon 2^E\to \Z_{\ge 0}$ is a \emph{$d$-polymatroid} if $f(e)\le d$ for every $e\in E$. In algorithmic problems, a polymatroid is given via its evaluation oracle. 

Next, we define the notion of \emph{independent sets} and \emph{generators} of a polymatroid and define the associated covering and packing problems. Let $f\colon 2^E\to \Z_{\ge 0}$ be a polymatroid. By submodularity, $f(I)\leq\sum_{e\in I}f(e)$ for every $I\subseteq E$. We call $I\subseteq E$ \emph{independent} if $f(I)=\sum_{e\in I}f(e)$, and denote the \emph{family of independent sets} by $\cI_f$.\footnote{This notion was called a matching of a polymatroid by Lov\'asz~\cite{lovasz1980matroid}; more recently, C\u{a}linescu and Calinescu~\cite{calinescu2025twoforone} studied the maximum-cardinality independent set problem for the same notion of independence.} It is not difficult to see that $\cI_f$ is downward closed, although in general it is not a matroid. A set $B\subseteq E$ is a \emph{generator} if $f(B)=f(E)$. If $f$ is the rank function of a loopless matroid, these definitions give back the usual notions of independent sets and generators of the matroid.\footnote{We use the term \emph{generator} throughout; in matroid theory, these sets are often called \emph{spanning} sets. A minimal spanning set in a matroid is a base. \cite{CCV09} referred to minimal generators as bases in keeping with matroid terminology.} A \emph{covering} is a partition of $E$ into members of $\cI_f$, and the \emph{covering/coloring number} $\chi(f)$ is the minimum number of sets in such a partition; equivalently, the minimum number of colors needed to color the ground set $E$ so that each color is an independent set. An $\alpha$-approximate covering is a partition of $E$ into at most $\alpha\cdot\chi(f)$ many independent sets. A \emph{packing} is a collection of disjoint generators of $f$, and the \emph{packing number} $\kappa(f)$ is the maximum number of pairwise disjoint generators of $f$.  An $\alpha$-approximate packing is a collection of at least $\kappa(f)/\alpha$ pairwise disjoint generators of $f$.  Computing the covering number and the packing number of certain explicitly given polymatroids is known to be NP-hard \cite{berczi2021complexity, FHKS02}.  Our goal is twofold. First is to relate the packing and covering numbers to their natural upper and lower bounds, respectively, within approximation factors. Second is to design polynomial-time algorithms to find an approximate packing and an approximate covering of a given $d$-polymatroid.

\paragraph{Covering by independent sets.}
We formulate a lower bound for the covering number $\chi(f)$. 
For $e\in E$ and $T\subseteq E$, let $f(e\,|\,T)\coloneqq f(T\cup\{e\})-f(T)$. 
We note that the quantity $f(e)-f(e\,|\,T)$ measures the loss in the marginal value of $e$ in the presence of $T$. 
Suppose $I\in \cI_f$ is independent. Then, submodularity implies that $\sum_{e\in I}f(e\,|\,T)\ge f(I\,|\,T)$ and consequently, $\sum_{e\in I}(f(e)-f(e\,|\,T))\le f(I)-f(I\,|\,T)\le f(T)$, where the last inequality is because $f(I)\le f(I\cup T)$ by monotonicity. Therefore, if $E$ can be covered by $q$ independent sets, then we necessarily have that $\sum_{e\in E}(f(e)-f(e\,|\,T))\leq q\cdot f(T)$ for every $T\subseteq E$.
Motivated by this observation, we introduce 
\begin{equation}
    \chi^\circ(f)\coloneqq\max\left\{\left\lceil\frac{\sum_{e\in E}(f(e)-f(e\,|\,T))}{f(T)}\right\rceil\colon T\subseteq E,\, f(T)>0\right\}. \label{eq:chi}
\end{equation}
We have already shown that $\chi^\circ(f)\leq\chi(f)$. 
If $f$ is a matroid rank function, 
then $\chi^\circ(f)=\chi(f)$ by the matroid union theorem. 
One can obtain a relatively simple $O(d \log |E|)$-approximation for covering via a set cover type analysis; there is a $d$ approximation for the maximum cardinality independent set in $\cI_f$ via a greedy algorithm, and one can use this to repeatedly find independent sets to cover all elements. The main interest here is to find an approximation that is independent of $|E|$ and has a small dependence on $d$. 
Our first result shows that the lower bound $\chi^\circ(f)$ is within an $O(d)$-factor of $\chi(f)$ for $d$-polymatroids.


\begin{restatable}{theorem}{cover} \label{thm:cover}
    Given a value oracle for a $d$-polymatroid $f$, a covering of the ground set by at most $(2d-1)\cdot\chi^\circ(f)-(2d-2)$ independent sets of $f$ can be found in exponential time.
\end{restatable}

The proof of \cref{thm:cover} does not give a polynomial-time algorithm. Our second result is algorithmic. 

\begin{restatable}{theorem}{algoresult} \label{thm:algorithm}
    Given a value oracle for a $d$-polymatroid $f$, a covering of the ground set by at most $(4d-2)\cdot\chi^\circ(f)$ independent sets of $f$ can be found in polynomial time.
\end{restatable}

For the case of intersection of $d$ matroids,  Theorem~\ref{thm:cover} leads to a constructive proof of the $(2d-1)$-approximate covering by common independent sets, matching the existential bound in \cite{aharoni2025coloring}. 
Theorem~\ref{thm:algorithm} gives a polynomial-time algorithm to find a $(4d-2)$-approximate covering, thus improving on the $(d^2-d)$-approximation algorithm of~\cite{arndt2026approximation}.

\paragraph{Packing generators.}
We recall an upper bound for the packing number $\kappa(f)$ formulated by C\u{a}linescu, Chekuri, and Vondr\'ak~\cite{CCV09}.
For every $T\subseteq E$ and every generator $B$, we have that $\sum_{e\in B}f(e\,|\,T)\geq f(B\mid T)=f(E)-f(T)$, where the first inequality is by submodularity and the second equality is because $B$ is a generator. 
Therefore, if there exist $k$ pairwise disjoint generators, then $\sum_{e\in E}f(e\,|\,T)\geq k\cdot\left(f(E)-f(T)\right)$. Motivated by this observation, \cite{CCV09} introduced 
\begin{equation}
\kappa^\circ(f)\coloneqq \min\left\{\left\lfloor\frac{\sum_{e\in E}f(e\mid T)} {f(E)-f(T)}\right\rfloor \colon T\subseteq E,\, f(T)<f(E) \right\}.\label{eq:kappa}
\end{equation}
and observed that $\kappa(f)\leq\kappa^\circ(f)$. 
Again, if $f$ is a matroid rank function, then $\kappa(f)=\kappa^\circ(f)$ by the matroid union theorem. 
C\u{a}linescu, Chekuri, and Vondr\'ak~\cite{CCV09} 
gave a polynomial-time algorithm to compute an $O(\log{f(E)})$-approximate packing by showing that $\kappa^\circ(f)\le c\cdot\log{f(E)}\cdot  \kappa(f)$ for some constant $c$. 
They also showed that $\kappa^{\circ}(f)$ is NP-hard to compute for certain explicitly given polymatroids. 
C\u{a}linescu, Chekuri, and Vondr\'ak~\cite{CCV09} observed that $f(E)$ could be much larger than the singleton function value bound $d$ and raised the question of whether $\kappa(f)$ admits an $O(\log{d})$-approximation for $d$-polymatroids; such
an approximation holds for fractional packing \cite{CCV09} and for some interesting special cases \cite{FHKS02, bollobas2013cover}. 
However, for general $d$-polymatroids, it was unclear if $\kappa(f)$ can be approximated within a factor that depends only on $d$. We make progress on this question by establishing an $O(d)$-approximation for packing generators.

\begin{restatable}{theorem}{packing} \label{thm:packing}
    For every $d$-polymatroid $f$, $\kappa(f) \geq \lfloor\kappa^\circ(f)/d\rfloor$. Moreover, given a value oracle for $f$, a family of at least $\lfloor\kappa^\circ(f)/d\rfloor$ pairwise disjoint generators can be found in polynomial time.
\end{restatable}





\medskip

Table~\ref{tab:comparison} compares previously known bounds with those proved in this work. We emphasize that our techniques are substantially different from earlier approaches. For covering by independent sets, previous existential results were via topological methods while our existential result is based on a combinatorial augmentation procedure with exponential run-time.
The previous algorithmic result used iterative rounding, while our algorithm uses a push-relabel approach. 
Moreover, previous algorithmic results achieved an $O(d^2)$-approximate covering for the special case of common independent sets of $d$ matroids. In contrast, our algorithmic result achieves an $O(d)$-approximate covering for the more general setting of $d$-polymatroids. 
For the packing generators problem the previous approach was based on a simple random coloring approach that relies on concentration bounds, although it can be derandomized. In contrast, our approach here is a direct reduction to matroid union through the Edmonds--Rota matroid associated with the polymatroid. We outline our techniques in Section~\ref{sec:techniques}. 


\begin{table}[ht]
    \centering
    \footnotesize
    \setlength{\tabcolsep}{3.5pt}
    \renewcommand{\arraystretch}{1.08}
    \begin{tabularx}{\textwidth}{
        @{}
        >{\raggedright\arraybackslash}p{0.10\textwidth}
        >{\raggedright\arraybackslash}p{0.15\textwidth}
        >{\raggedright\arraybackslash}X
        >{\raggedright\arraybackslash}X
        @{}
    }
        \toprule
        & Setting & Previous work & This paper \\
        \midrule

        \multicolumn{4}{@{}l}{\textbf{Covering by independent sets}} \\

        Existential
        & $d$-polymatroids
        & $d\cdot\chi^*(f)$~\cite{aharoni2012edge}
        & $(2d-1)\cdot\chi^\circ(f)-(2d-2)$\hfill (Thm.~\ref{thm:cover})
        \\

        Algorithmic
        & $d$-polymatroids
        & ---
        & $(4d-2)\cdot\chi^\circ(f)$\hfill (Thm.~\ref{thm:algorithm})
        \\

        Existential
        & $d$ matroids
        & $(2d-1)\cdot\chi_{\max}-(2d-2)$~\cite{aharoni2025coloring}

          $d=2$: $\chi(\cM_1)+\chi(\cM_2)$~\cite{berger2025coloring}
        & $(2d-1)\cdot\chi_{\max}-(2d-2)$\hfill (Cor.~\ref{cor:mat_cov})
        \\

        Algorithmic
        & $d$ matroids
        & $(d^2-d)\cdot\chi_{\max}$~\cite{arndt2026approximation}

          $d=2$: $2\cdot\chi_{\max}$~\cite{arndt2026approximation}
        & $(4d-2)\cdot\chi_{\max}$\hfill (Cor.~\ref{cor:mat_cov})
        \\

        \addlinespace[1mm]
        \multicolumn{4}{@{}l}{\textbf{Packing generators}} \\

        Algorithmic
        & $d$-polymatroids
        & $\Omega(\kappa^\circ(f)/\log f(E))$~\cite{CCV09}
        & $\lfloor\kappa^\circ(f)/d\rfloor$\hfill (Thm.~\ref{thm:packing})
        \\

        Algorithmic
        & $d$ matroids
        & $d=2$: $\lfloor\kappa_{\min}/2\rfloor$
          existentially~\cite{aharoni2006intersection}
        & $\lfloor\kappa_{\min}/d\rfloor$\hfill (Cor.~\ref{cor:mat_pac})
        \\

        \bottomrule
    \end{tabularx}

    \vspace{1mm}
    \parbox{\textwidth}{\scriptsize
    Here $\chi_{\max}=\max_i\chi(\cM_i)$, $\kappa_{\min}=\min_i\kappa(\cM_i)$, and $\chi^*(f)$ is the fractional covering number. For $f=\sum_i r_i$, we have $\chi^\circ(f)\leq\chi_{\max}$ when the matroids are loopless, while $\kappa^\circ(f)\geq\kappa_{\min}$ without this assumption. The algorithmic bounds in the last column are polynomial-time.}
    \caption{Comparison with previous covering and packing results.}
    \label{tab:comparison}
\end{table}

\subsection{Applications and connections}
\label{sec:applications}
Matroids and intersections of matroids already capture a large number of concrete and abstract problems. We are further generalizing to $d$-polymatroids. Thus, the covering and packing problems studied here specialize to several classical problems in matroid theory and combinatorial optimization. Our work yields constructive and efficient algorithms for all these problems.
 In this section, we outline a few applications and connections to motivate the modeling power of the
 framework. 

\paragraph{Intersection of matroids.}

Let $\cM_1,\ldots,\cM_d$ be matroids over the same ground set, with rank functions $r_1,\ldots,r_d$, and set $f\coloneqq r_1+\cdots+r_d$. Then $f$ is a $d$-polymatroid, and its generators are precisely the common generators of the matroids. If the matroids are loopless, then the independent sets of $f$ are precisely their common independent sets. Consequently, our results give new bounds for both covering and packing intersections of matroids.

Let $\chi_{\max}\coloneqq \max_i\chi(M_i)$. Then we can show that $\chi^{\circ}(f)\le\chi_{\max}$ (Lemma~\ref{lemma:chicirc_chimax}) and consequently, the ground set can be covered by at most $(2d-1)\cdot\chi_{\max}-(2d-2)$ common independent sets. Moreover, a covering by at most $(4d-2)\cdot\chi_{\max}$ common independent sets can be found in polynomial time. This improves on the known $(d^2-d)$-approximation relative to $\chi_{\max}$ \cite{arndt2026approximation} for $d \ge 5$ and gives the first $O(d)$-factor polynomial-time algorithm for arbitrary $d$. On the packing side, if every $M_i$ contains $\kappa_{\min}$ pairwise disjoint bases, then $\lfloor \kappa_{\min}/d\rfloor$ pairwise disjoint common generators can be found in polynomial time. As far as we know, no efficient 
algorithm was known for this problem with an approximation ratio that depends only on $d$. 
We give the details in Section~\ref{sec:app}.

\paragraph{Matroid parity.} 

For $d=2$, the independence systems $\cI_f$ are precisely the independence systems arising in matroid parity (also called matroid matching) \cite{lawler1976parity,lovasz1980matroid} which we recall now. Let $\cM$ be a matroid whose ground set is partitioned into pairs $P_e$, indexed by $e\in E$. A set $I\subseteq E$ is \emph{parity-independent} if $\bigcup_{e\in I} P_e$ is independent in $\cM$. Note that pairs that are themselves dependent can be deleted, as they cannot appear in a parity-independent set. Define $f(X)\coloneqq r_{\cM}\left(\bigcup_{e\in X} P_e\right)$. Then $f$ is a $2$-polymatroid with $f(e)=2$ for every $e\in E$, and $I\in\cI_f$ if and only if $f(I)=2\cdot|I|$, which holds precisely if $\bigcup_{e\in I} P_e$ is independent in $\cM$. Conversely, one can also show that independent sets of a $2$-polymatroid can be represented as parity-independent sets.
Matchings in non-bipartite graphs are a special case, and these and other structures cannot be captured by intersections of matroids. Our covering results apply directly to partitioning the  pairs of a matroid-parity instance into parity-independent sets. Our initial motivation for considering $d$-polymatroids came from the problem of investigating tight bounds for packing generators of a special case of parity independent sets related to 3-uniform hypergraphs.

\paragraph{Coverage functions and dominating sets.}
Let $\cH=(V,E)$ be a hypergraph whose hyperedges have size at most $d$, and define $f(S)\coloneqq|\bigcup_{e\in S}e|$ for $S\subseteq E$. Equivalently $\cH$ defines a set system in which each set has size at most $d$. Then $f$ is a $d$-polymatroid, and $I\in\cI_f$ if and only if the hyperedges in $I$ are pairwise disjoint. Thus covering by independent sets of $f$ is equivalent to edge-coloring of $\cH$ and it is easy to do this using $d \Delta$ colors where $\Delta$ is the maximum degree of a vertex.

The packing side is not as easy. A set $B\subseteq E$ is a generator if and only if $\bigcup_{e\in B}e=\bigcup_{e\in E}e$, so generators are precisely the edge covers of the vertices covered by $\cH$ (equivalently set covers). Thus the packing is asking for a maximum number of disjoint set covers. 
The natural upper bound is $\delta$, the minimum degree among vertices covered by $\cH$. For this special case, Bollob\'as, Pritchard, Rothvo{\ss}, and Scott~\cite{bollobas2013cover} obtained an $O(\log d)$ approximation through discrepancy based ideas. Closely related to this is the question of partitioning the vertices of a graph into dominating sets for which an $O(\log \Delta(G))$ approximation is known \cite{FHKS02}. For these problems, our generic packing result yields an $O(d)$-approximation.

\paragraph{Hypergraph connectivity.}

Let $\cH=(V,E)$ be a hypergraph in which every hyperedge has size at most $d+1$, and let $c(S)$ denote the number of connected components of $(V,S)$. Define $f(S)\coloneqq |V|-c(S)$ for $S\subseteq E$. Then $f$ is a $d$-polymatroid, with $f(e)=|e|-1$. The marginal value $f(e\,|\,S)$ is one less than the number of connected components of $(V,S)$ that $e$ intersects. A set $I$ belongs to $\cI_f$ if and only if $|V|-c(I)=\sum_{e\in I}(|e|-1)$, that is, the incidence graph of $(V,I)$ is a forest (also called a Berge forest). Hence $\cI_f$ consists of the acyclic hyperedge sets. When every hyperedge has size two, this is the usual graphic matroid of the underlying graph: $f$ is its rank function and $\cI_f$ is the family of forests. Thus, the covering problem here corresponds to partitioning the edge set of a hypergraph $H$ into Berge forests which generalizes the notion of arboricity from graphs to hypergraphs. Our results yield an $O(d)$-approximation and we are not aware of prior results that achieve a bound that depends only on $d$. 

Now we consider packing. A set $B\subseteq E$ is a generator if and only if $c(B)=c(E)$. In particular, if $\cH$ is connected, then generators are precisely the connected spanning subhypergraphs. Unlike for graphs, packing such subhypergraphs is not a matroid packing problem: the hypergraphic matroid corresponds to the stronger notion of partition-connectivity, while deciding whether a hypergraph can be decomposed into two connected spanning subhypergraphs is NP-hard~\cite{frank2003decomposing}. C\u{a}linescu, Chekuri, and Vondr\'ak~\cite{CCV09} obtained a logarithmic approximation in $|V|$ for this problem. In fact, this packing problem was the main motivation for their work. They asked if the $O(\log |V|)$ approximation can be improved to $O(\log d)$ in the more general setting of $d$-polymatroids. For hypergraphs whose edges have size at most $d+1$, \cref{thm:packing} gives a polynomial-time $O(d)$ approximation.

\subsection{Overview of techniques and other related work}
\label{sec:techniques}

We give a high-level overview of the main ideas behind the proofs of Theorems \ref{thm:cover}, \ref{thm:algorithm}, and \ref{thm:packing}.


\paragraph{The covering theorem.} The proof of \cref{thm:cover} is based on an augmenting procedure. Starting from a partial coloring, we try to insert an uncolored element $h$ into one of the color classes; such a tuple of element and color forms an ``adding pair''. 
If the insertion violates independence of the color class, we identify a ``blocking set'' after removing which the independence is maintained. The blocking set can have size larger than one, in which case one can build a hyperedge whose head is the adding element and whose tail is the blocking set. We then try to reinsert the elements in the blocking set elsewhere. A hypertree structure naturally arises: the root hyperedge has head $h$, followed by hyperedges whose heads are attached to tails of the previous layers. As we keep growing the tree and discovering more elements, the insertion will eventually become successful on some leaf hyperedge, in which case we (re)color its head. In the special case of matroids, our algorithm recovers Edmonds' matroid union algorithm \cite{edmonds1965minimum}, which builds an exchange graph for all color classes, and one keeps finding augmenting paths to recolor elements. 

To generalize Edmonds' algorithm to polymatroids, there are two main difficulties. First, the tree structure prevents us from efficiently finding a full augmenting path in one shot. We address this with a \emph{local search} algorithm where we build one hyperedge at a time, corresponding to a local swap that represents a basis exchange. We maintain a search sequence of hyperedges, and whenever a successful insertion is found, we (re)color the element and delete it from the tree, along with everything added afterwards. The local search idea has found successful applications in hypergraph matchings \cite{haxell1995condition,annamalai2016finding}, the restricted Santa Claus problem \cite{asadpour2012santa,annamalai2017combinatorial}, and its matroidal versions \cite{davies2020tale,bamas2024santa}. 

The second difficulty we have to deal with that does not seem to show up in previous settings is that these insertions are not independent: an exchange made later in the procedure may invalidate earlier exchanges. To address this, we make dependent choices of adding elements and blocking sets based on the augmenting tree we built so far; the local search procedure makes this possible. In particular, we pick the adding element for a color class to be independent from the current augmenting tree restricted to that color. This ensures that once an exchange is performed, the earlier exchanges remain valid so one can do the exchanges one by one.

To prove that the algorithm does not get stuck, we reserve $(2d-1)\cdot\chi^\circ(f)$ colors and prove that we can always expand the tree by finding a new adding pair. If such a pair does not exist, every element we discovered so far has a small marginal value wrt the current augmenting tree. This is true for all of the $(2d-1)\cdot \chi^\circ(f)$ colors. Together with an upper bound on the size of the current augmenting tree, we derive a contradiction to the definition of $\chi^\circ(f)$.


\paragraph{The push-relabel algorithm.} The proof of \cref{thm:algorithm} maintains pairwise disjoint independent sets $S_1,\dots,S_k$ together with a positive integer level for each element. The initial sets are empty and levels are $1$. 
For an uncovered element $a$ and a color class $S_j$, a local repair identifies a ``blocking set'' $B\subseteq S_j$ such that $(S_j\setminus B)\cup\{a\}$ is independent. 

There are two operations. If the repair is cheap compared with the current level of $a$, we push $a$ into $S_j$ and uncolor the elements of $B$. Otherwise, the level of $a$ is increased. This is similar in spirit to the push-relabel algorithm of Frank and Miklós for matroid partitioning \cite{frank2012simple}.

To prove polynomial running time, we need to bound the number of relabels. For every color $j$ and level $t$, we keep track of the elements that have been pushed to color $j$ above level $t$. Thus, at any stage of the algorithm, this historical set contains all elements currently assigned to color $j$ whose level is greater than $t$, as well as some elements that may since have been removed. The $f$-values of the historical sets can be bounded in terms of the total level of the colored elements. Applying the inequalities defining $\chi^\circ(f)$ then bounds the total level, and hence the number of relabels.

\paragraph{The packing theorem.} The proof of \cref{thm:packing} goes back to matroid union. Given a polymatroid $f$, we consider the \emph{induced matroid} introduced by Edmonds and Rota \cite{EdmondsRota1966,Edmonds1970} over the same ground set. It turns out that every base of the induced matroid is a generator of the polymatroid \cite{Nguyen1978,Pokidkin2026}. 
The inequalities defining $\kappa^\circ(f)$ imply the rank inequalities needed to pack $\lfloor\kappa^\circ(f)/d\rfloor$ bases of this matroid. These bases are generators of $f$, and the matroid union algorithm gives the algorithmic statement as well.


\subsection{Previous work}
\label{sec:previous}

The problems considered here are connected to several lines of work on matroid covering, approximation algorithms, and polymatroid packing. We summarize the results most closely related to ours.

\paragraph{Covering by common independent sets.} 

There is a long line of work focusing on the intersections of matroids. Davies and McDiarmid~\cite{davies1976disjoint} proved that if two matroids are strongly base orderable, then the covering number of their intersection coincides with the maximum of their individual covering numbers. Bérczi and Schwarcz~\cite{berczi2024partitioning} considered relaxations of strongly base orderability and proved analogous structural results. For the general case, Aharoni and Berger~\cite{aharoni2006intersection} proved that if two matroids are respectively $p$- and $q$-coverable and $p$ divides $q$, then their intersection can be covered by $p+q$ common independent sets. They conjectured, in particular, that two $k$-colorable matroids can always be covered by $k+1$ common independent sets. Aharoni, Berger, and Ziv~\cite{aharoni2012edge} verified this for $k=2$, as well as further special cases, and formulated a related conjecture for $2$-polymatroids. They also proved a factor-$2$ bound in terms of the fractional covering number for arbitrary $2$-polymatroids. More generally, their result~\cite[Theorem~3.6]{aharoni2012edge} gives a factor-$d$ bound for $d$-polymatroids. Berger and Guo~\cite{berger2025coloring} removed the divisibility assumption from the $p+q$ theorem of~\cite{aharoni2006intersection}. Aharoni, Berger, Guo, and Kotlar~\cite{aharoni2025coloring} considered intersections of an arbitrary number of matroids and proved $\chi(\cM_1,\dots,\cM_d)\leq(2d-1)\cdot \max_i\chi(\cM_i)$. The parameter $\chi^\circ(f)$ used in the present paper is different from the fractional covering number. Removing the ceiling in \eqref{eq:chi} gives a lower bound on the fractional covering number, and this lower bound can be strict. We are not aware of this parameter having been considered previously.

\paragraph{Algorithms.}
The algorithmic study of matroid-intersection covering is much more recent. Im, Moseley, and Pruhs~\cite{im2021matroid} introduced partition decompositions, while B\'erczi, Schwarcz, and Yamaguchi~\cite{berczi2021list} developed the closely related approach of reductions to partition matroids. Leichter, Moseley, and Pruhs~\cite{leichter2021efficient} obtained a tight reduction of a gammoid to a partition matroid, while their subsequent work~\cite{leichter2022impossibility} showed that constant-size partition decompositions cannot handle all binary matroids. Further results on matroid partition properties were obtained by Abdolazimi, Karlin, Klein, and Oveis Gharan~\cite{abdolazimi2023matroid}. Arndt, Moseley, Pruhs, and Zlatin~\cite{arndt2025efficiently} gave a polynomial-time algorithm when one matroid is arbitrary and the others are partition matroids, using $1+\sum_i(\chi(\cM_i)-1)$ colors. Arndt, Moseley, Pruhs, Swamy, and Zlatin~\cite{arndt2026approximation} then obtained the first guarantees for an arbitrary number of general matroids whose approximation ratio depends only on the number of matroids. Their algorithm uses $2\cdot \chi_{\max}$ colors for two matroids and $d(d-1)\cdot \chi_{\max}$ colors for $d$ matroids, where $\chi_{\max}=\max_i\chi(\cM_i)$. More recently, Arndt, Moseley, Pruhs, and Zlatin~\cite{arndt2026matroid} obtained an $O(d\log d)$ approximation when the covering number of at least one of the matroids is sufficiently large. In contrast, \cref{thm:algorithm} gives a linear dependence on $d$ without such an assumption. \cite{arndt2025efficiently} also obtain an asymptotic result for the case of two matroids. In particular, they showed that one can color the common independent sets of two matroids with $(1+\eps)\cdot \max\{\chi(M_1),\chi(M_2)\}$ when $\max\{\chi(M_1),\chi(M_2)\}$ is sufficiently large. This has implications for the asymptotic version of Rota's basis conjecture and we refer the reader to \cite{arndt2025efficiently} and a recent work of Montgomery and Sauermann \cite{MontgomerySauermann2025} for more details. 


\paragraph{Packing generators.} 

C\u{a}linescu, Chekuri, and Vondr\'ak~\cite{CCV09} introduced the packing problem for generators of a general polymatroid; they use the term \emph{base} for a set $B$ satisfying $f(B)=f(E)$. They proved that one can find $(1-o(1))\cdot \kappa^\circ(f)/\ln f(E)$ pairwise disjoint generators in randomized polynomial time. They also observed that, via LP duality and the approximation ratio for the submodular set cover problem \cite{Wol82}, an $O(\log d)$ approximation can be obtained for the fractional packing problem. They asked whether a similar dependence can be obtained for integer packing. Special cases of generator packing had been studied separately. 
Feige, Halld\'orsson, Kortsarz and Srinivasan~\cite{FHKS02} showed that the domatic number of a graph $G$ (the maximum number of vertex disjoint dominating sets) with maximum degree $\Delta$ and minimum degree $\delta$ is $\Omega(\frac{\delta}{\log \Delta})$. For a coverage function, generators are set covers. Bollob\'as, Pritchard, Rothvo{\ss}, and Scott~\cite{bollobas2013cover} showed that if the sets have size at most $d$ and every point is covered at least $\delta$ times, then they can be partitioned into $\Omega(\delta/\log d)$ covers, and this dependence on $d$ is tight up to constant factors. Note that the result in \cite{bollobas2013cover} implies the one in \cite{FHKS02} within constant factors, but not the other way around.
C\u{a}linescu, Chekuri, and Vondr\'ak~\cite{CCV09} also considered the hypergraph-connectivity polymatroid $f(S)=|V|-c(S)$ explicitly, obtaining a logarithmic approximation for packing connected spanning subhypergraphs. 
For intersections of two matroids, Aharoni and Berger~\cite{aharoni2006intersection} considered the relaxation in which one asks for disjoint generators rather than common bases. They showed that if each of the two matroids contains $k$ pairwise disjoint bases, then there exist $\lfloor k/2\rfloor$ pairwise disjoint generators. Applying \cref{thm:packing} to the sum of the rank functions of two matroids gives the same bound algorithmically, while the theorem applies to an arbitrary number of matroids and, more generally, to every $d$-polymatroid.


\section{Preliminaries}
An element $e$ is a self-loop if $f(e)=0$. Deleting self-loops does not change $\chi^\circ(f)$, $\chi(f)$, $\kappa^{\circ}(f)$, and $\kappa(f)$. Therefore, we  assume wlog that $f(e)>0$ for every $e\in E$ in the rest of the paper. 
For an element $e\in E$ and a subset $T\subseteq E$, we say $e$ is \emph{spanned} by $T$ if $f(e)>f(e\mid T)$, and \emph{independent from $T$} otherwise. We write $\spa(T)\coloneqq \{e\in E\colon f(e\,|\,T)<f(e)\}$. More generally, a subset $X\subseteq E$ is \emph{spanned} by $T$ if every $e\in X$ is spanned by $T$, and \emph{independent from} $T$ if $f(X\mid T)=\sum_{e\in X}f(e)$. 
For $T\subseteq E$, we say $f(T)$ is the \emph{rank} of $T$. 

\paragraph{Packing and covering in matroids.}
In the special case of $f=r$ being a matroid rank function, the covering number and packing number can be explicitly determined by the matroid union theorem \cite{edmonds1965minimum,edmonds1965transversals}
\begin{lemma}[Edmonds]\label{lemma:Edmonds}
    A matroid $\cM=(E,\cI)$ with rank function $r$ has covering number $\chi(r)$ and packing number $\kappa(r)$ of the following forms:
    \begin{align}
        \chi(r)&=\max\left\{\roundup{\frac{|S|}{r(S)}}: S\subseteq E, r(S)>0\right\}\label{eq:matroid_cover}\\
        \kappa(r)&=\min\left\{\rounddown{\frac{|E\setminus S|}{r(E)-r(S)}}: S\subseteq E, r(S)<r(E)\right\} \label{eq:baspack}.
    \end{align}
\end{lemma}
In both formulas, it suffices to take $S$ to be a closed set of the form $\spa(T)$. Then, our bounds give the exact covering and packing numbers $\chi^\circ(r)=\chi(r)$ and $\kappa^\circ(r)=\kappa(r)$, respectively.

\paragraph{Lower bound on the covering number.} 
We give an intuitive explanation for the lower bound $\chi^{\circ}(f)$. Let us consider an arbitrary subset $T\subseteq E$. 
Restricting the coloring to $\spa(T)$, every element in $\spa(T)$ has to be covered by some independent set of $\spa(T)$. Such an independent set is spanned by $T$, and we show in Lemma~\ref{lemma:maximal_indset} that it has size at most the rank $f(T)$ of $T$. Therefore, we need at least $|\spa(T)|/f(T)$ colors. When $f=r$ is a matroid rank function, we have $r(\spa(T))=r(T)$, recovering the standard size-over-rank bound \eqref{eq:matroid_cover} on the covering number.
The bound $\chi^\circ(f)$ can improve the size-over-rank bound by at most a factor $d$, since $\sum_{e\in E} (f(e)-f(e\mid T))=\sum_{e\in \spa(T)} (f(e)-f(e\mid T))\ge |\spa(T)|$. 
Therefore, $\chi^\circ(f)$ gives a stronger lower bound than the standard size-over-rank bound.

\begin{lemma}\label{lemma:maximal_indset}
    For every subset $T\subseteq E$, if an independent set $I$ is spanned by $T$, then $|I|\le f(T)$.
\end{lemma}
\begin{proof}
    By definition of span, $f(e)>f(e\mid T)$ for every $e\in I$. Moreover,
    \[
        \sum_{e\in I} f(e)=f(I)\le f(I\cup T)=f(T)+f(I\mid T)\le f(T)+\sum_{e\in I}f(e\mid T),
    \]
    where the first equality follows from the independence of $I$; the first inequality follows from monotonicity; the second inequality follows from submodularity. Since for every $e\in I$, $f(e)-f(e\mid T)$ is a positive integer, we have 
    \[
    |I|\le \sum_{e\in I} \big(f(e)-f(e\mid T)\big)\le f(T).\qedhere
    \]
\end{proof}

\paragraph{Deficiency function.} Given a set function $f\colon 2^E \rightarrow \R$ we define the associated \emph{deficiency function} $\widetilde{f}\colon 2^{E}\rightarrow \R$ as follows:
\begin{equation}\label{eq:def_g}
    \widetilde{f}(X)\coloneqq f(X)-\sum_{e\in X} f(e) \quad \text{for all}\ X\subseteq E.
\end{equation}
Note that $\widetilde{f}$ is submodular for a polymatroid $f$, but it is not necessarily monotone. A subset $X\subseteq E$ is independent in $f$ if and only if $\widetilde{f}(X)\ge 0$. For disjoint subsets $S\subseteq E$ and $X\subseteq E\setminus S$, we have $\widetilde{f}(X\mid S)=f(X\mid S)-\sum_{e\in X} f(e)$; hence, $X$ is independent from $S$ if and only if $\widetilde{f}(X\mid S)\ge 0$. We use $\widetilde{f}$ to measure the violation of independence in the algorithm.

The lemma below follows from  standard uncrossing arguments and polynomial-time algorithms for submodular minimization \cite{schrijver2000combinatorial,iwata2001combinatorial}.

\begin{lemma}\label{lemma:unique-minimal}
    Let $g\colon 2^E\rightarrow \R$ be a submodular function. Then, $g$ has a unique minimal minimizer which can be found in polynomial time.
\end{lemma}

\paragraph{Induced matroid from polymatroid.} Let $f\colon 2^E\rightarrow \Z_{\ge 0}$ be a $d$-polymatroid. The \emph{induced matroid} $\cM_f$ of $f$ is defined over the same ground set $E$, with a set $I\subseteq E$ being independent if \[|I\cap S|\le f(S) \quad\text{for all}\ S\subseteq E.\] Let $r_f\colon 2^E\rightarrow \Z_{\ge 0}$ denote the rank function of $\cM_f$. The following lemma follows from the matroid union theorem, see e.g. \cite[Theorem 8]{Edmonds1970}.

\begin{lemma}\label{lemma:rank_induced}
    Let $\cM_f$ be the induced matroid of $f$ and let $r_f\colon 2^E\rightarrow \Z_{\ge 0}$ be its rank function. Then, \begin{equation}\label{eq:polymatroidmatroid}
    r_f(S)\coloneqq \min_{T\subseteq S}\{f(T)+|S\setminus T|\}\quad \text{for all}\ S\subseteq E.
\end{equation} 
\end{lemma}



It turns out that the bases of the induced matroid $\cM_f$ are generators of the polymatroid $f$. This is a consequence of Nguyen \cite[Theorem 1.4.3 (ii)]{Nguyen1978}, and later Pokidkin \cite[Theorem 3.4]{Pokidkin2026} gives an explicit statement as follows. We give a self-contained proof.

\begin{lemma}[Nguyen, Pokidkin]\label{lemma:base_generator}
    Let $f$ be a polymatroid and $\cM_f$ be the induced matroid of $f$. Then, every base of $\cM_f$ is a generator of $f$.
\end{lemma}
\begin{proof}
    Let $B$ be an arbitrary base of $\cM_f$. Then, $|B|=r_f(E)$, where $r_f$ is the rank function of $\cM_f$. Let $X\subseteq E$ be an arbitrary minimizer of \eqref{eq:polymatroidmatroid} for $S=E$, so $r_f(E)=f(X)+|E\setminus X|$. Since $B\cap X\subseteq B$ is independent in $\cM_f$, $|B\cap X|\le f(B\cap X)$. Then,
    \[
    |B|=|B\cap X|+|B\setminus X|\le f(B\cap X)+|B\setminus X| \le f(X)+|E\setminus X|=r_f(E)=|B|,
    \]
    which implies equality holds throughout. In particular, $f(B\cap X)=f(X)$ and $|B\setminus X|=|E\setminus X|$. The latter implies $B\cup X=E$. Then, by submodularity,
    \[
    f(B)+f(X)\ge f(B\cup X)+f(B\cap X)=f(E)+f(X),
    \]
    i.e., $f(B)\ge f(E)$, which means $B$ is a generator of $f$.
\end{proof}

\section{Exponential-time \texorpdfstring{$(2d-1)$}{(2d-1)}-approximate covering}\label{sec:local_search}
In this section, we prove Theorem~\ref{thm:cover}. Let $f\colon 2^E\rightarrow \Z_{\ge 0}$ be the polymatroid of interest. 
For a positive integer $k$, a \emph{$k$-coloring} of a subset $S\subseteq E$ is a partition $S=S_1\sqcup \cdots \sqcup S_{k}$, and it is a \emph{valid} $k$-coloring if $S_j$ is an independent set for every $j\in [k]$.  

\begin{theorem}\label{thm:color-new-element}
    Let $f\colon 2^E\rightarrow \Z_{\ge 0}$ be a $d$-polymatroid and $k\coloneqq (2d-1)\cdot \chi^\circ(f)-(2d-2)$. 
    For every $S\subseteq E$ that admits a valid $k$-coloring and every element $h\in E\setminus S$, the subset $S\cup \{h\}$ admits a valid $k$-coloring. 
\end{theorem}


Set $k\coloneqq (2d-1)\cdot \chi^\circ(f)-(2d-2)$. Applying this theorem iteratively for each remaining uncolored element leads to a valid $k$-coloring of $E$, thereby proving Theorem~\ref{thm:cover}. The rest of the section is devoted to proving Theorem~\ref{thm:color-new-element}. 



\subsection{Algorithm}

We describe an algorithm that takes as input a subset $S\subseteq E$ along with a valid $k$-coloring, and an element $h\in E\setminus S$, and outputs a valid coloring for $S\cup \{h\}$. 

The algorithm tries to add the new element $h$ to a color class $S_j$. However, it may not succeed if $S_j \cup\{h\}$ is not independent. If so, we carefully identify a subset $R\subseteq S_j$ that ``blocks'' this addition so that $(S_j\setminus R)\cup \{h\}$ is independent. Next, for each element  $a\in R$, we try to recolor it by adding it to a new color class, and if the independence is violated, we collect more blocking sets.

The algorithm maintains a \emph{\bestname} $T=(T^1, T^2, T^3, \ldots)$. Here, $T^i=(a, j, R)$ is the $i$-th layer of the sequence that represents the attempt to color or recolor an element $a\in S\cup \{h\}$ using color $j\in [k]$, while the set $R\subseteq S_j$ is a canonically chosen subset that ``blocks'' the attempted recoloring. Some important aspects of the algorithm are the following.
First, this sequence can grow and shrink many times and we will argue about termination via a potential function. Second, the coloring of the elements $S$ can change as the algorithm proceeds.
We will later formally define the notion of the \emph{validity} of the \bestname with respect to a given coloring of $S$ and we will argue that the algorithm maintains validity.

The algorithm starts with the initial given coloring of $S$, an uncolored element $h$, and the empty sequence $T$ ($i = 0$).  We denote the \emph{adding element} of the tuple $T^i$ by $A(T^i)\coloneqq a$, \emph{proposed color} by $c(T^i)\coloneqq j$, and they together form an \emph{adding pair} $(a,j)$, whose \emph{blocking set} is denoted by $B(T^i)\coloneqq R$. 
Denote by $A(T)\coloneqq \bigcup_{i} A(T^i)$ and $B(T)\coloneqq \bigcup_{i} B(T^i)$ the union of all adding elements and blocking sets, respectively.
Further, for each color $j\in [k]$, denote by $A_j\coloneqq \bigcup_i\{A(T^i):c(T^i)=j\}$ and $B_j\coloneqq \bigcup_i\{B(T^i):c(T^i)=j\}$ the union of adding elements and blocking sets, respectively, from layers with proposed color $j$. We remark that elements in $B_j$ have color $j$.
We will see later that the algorithm will ensure that elements in $A_j$ do not have color $j$; otherwise, it does not make sense to attempt to recolor each of them with color $j$. 
We will also see later that the blocking sets in different layers are pairwise disjoint, hence they form a partition of $B(T)$.
We denote by $A_j^i, A_j^{<i}, A_j^{\le i}$ the set $A_j$ restricted to layer $i$, before $i$, and up to $i$, respectively; the sets $B_j^i, B_j^{<i}, B_j^{\le i}$ are also defined similarly. In particular, $A^i_j=B^i_j=\emptyset$ if the color of layer $i$ has $c(T^i)\neq j$. 
We will use $i$ consistently to denote the layer index and $j$ consistently to indicate a color. 

Suppose we have the current \bestname $T=(T^1, \ldots, T^{i-1})$. We attempt to build layer $T^i$ as follows. We pick an element $a\in B(T)\cup \{h\}$ and a color $j\in [k]$ such that 
\begin{equation}
f\big(a\mid A_j^{<i}\cup B_j^{<i}\big) = f(a), \label{eq:a-relative-independence}
\end{equation}
i.e., the element $a$ is independent from adding and blocking sets of color $j$ accumulated so far. The existence of such an adding pair $(a, j)$ is one of the key arguments in our proof (Lemma~\ref{lem:existence-adding-element}). We note that if the pair $(a, j)$ satisfies \eqref{eq:a-relative-independence}, then $a\not\in S_j$: if $a\in S_j$, then since $a\in B(T)$, it follows that $a\in B_j^{<i}$ and consequently, $f(a\mid A_j^{<i}\cup B_j^{<i})=0$ and thus, \eqref{eq:a-relative-independence} implies that $f(a)=0$, a contradiction to our assumption that $f(e)>0$ for all elements $e\in E$. For the same reason, $a\notin A_j^{<i}$, which means $a$ is disjoint from adding elements of previous layers whose color was $j$. 
Note that when $T$ is the empty sequence at the start of the algorithm, $A(T) = B(T) = \emptyset$, and hence the only candidate element to add is $a= h$. 

Once we identify the adding pair $(a,j)$, we define its \emph{blocking set} $R\subseteq S_j\setminus B_j^{<i}$ as the \emph{(inclusion-wise) minimal minimizer} of the following optimization problem:
\begin{equation}\label{eq:def_blocking}
    \min_{X\subseteq S_j\setminus B_j^{<i}} \widetilde{f}\big(X\mid \{a\}\cup A_j^{<i} \cup B_j^{<i}\big),
\end{equation}
Since $\widetilde{f}$ is submodular, by Lemma~\ref{lemma:unique-minimal}, $R$ is well-defined and can be found efficiently. If $R$ is nonempty, then its deficiency is strictly negative, otherwise $\emptyset$ would be the minimal minimizer. By definition, $R$ is disjoint from $B_j^{<i}$, the blocking sets corresponding to color $j$ from previous layers. Further, $R\subseteq S_j$, which implies inductively $B_j\subseteq S_j$, so the blocking sets across colors are also disjoint. 

In summary, we have the following properties of the algorithm:
\begin{fact}\label{fact:color}
    For an adding pair $(a,j)$ and its blocking set $R$, we have $a\notin S_j$ and $R\subseteq S_j$.
\end{fact}
\begin{fact}\label{fact:disjoint}
    For an arbitrary color $j$, the adding elements across layers with color $j$ are disjoint. The blocking sets across all layers are disjoint.
\end{fact}

To see why \eqref{eq:def_blocking} gives a good definition for a blocking set, observe that $\widetilde{f}\big(\emptyset\,|\, \{a\}\cup A_j^{<i}\cup B_j^{<i}\big)=0$, which implies that $R=\emptyset$ if and only if $\widetilde{f}\big(X\,|\,\{a\}\cup A_j^{<i}\cup B_j^{<i}\big)\ge 0$ for every $X\subseteq S_j\setminus B_j^{<i}$. The latter is equivalent to $S_j\setminus B_j^{<i}$ being independent from $\{a\}\cup A_j^{<i} \cup B_j^{<i}$, which together with \eqref{eq:a-relative-independence} implies that $\{a\}\cup S_j=\{a\}\cup B_j^{<i}\cup (S_j\setminus B_j^{<i})$ is independent, that is, we can add $a$ to the entire color class $S_j$ while maintaining independence. Below we discuss two cases based on whether the blocking set $R$ is empty and describe the steps separately.



\paragraph{Building case:} 
The blocking set $R\neq\emptyset$, 
which means that we tried to recolor $a$ with $j$ but it was blocked.
We perform a \emph{build} step as follows.
We build the $i$-th layer as the tuple $T^i=(a, j, R)$ and continue. We observe that the building cannot go on forever because building does not change the coloring and because of the disjointness property of blocking sets $B_j$ that we mentioned earlier. 


\paragraph{Collapsing case:}
The blocking set $R=\emptyset$, in which case $\{a\}\cup S_j$ is independent. 
The easy sub-case here is that $a=h$. 
If this happens it means that we can add $h$ to $S_j$ and terminate with a valid coloring of $S \cup \{h\}$. 

The more interesting and difficult case is when $a \neq h$. We perform a \emph{collapse} step as follows. Since $a \neq h$, it belongs to the current blocking set $B(T)$ and $i > 1$. We find the layer $i'<i$ such that $a\in B(T^{i'})$. By the disjointness property of the sets comprising $B(T)$, $i'$ is unique. 
Let $T^{i'} = (a',j',B(T^{i'}))$. Note that the color of $a$ is currently $j'$.
We remove $a$ from $S_{j'}$ and add it to $S_j$, thereby recoloring it from $j'$ to $j$. We then collapse the \bestname from layer $i'$ onward by updating $T\gets(T^1, \ldots, T^{i'-1})$. An important property that we will have to establish later is that the sequence
$(T^1, \ldots, T^{i'-1})$ is a valid \bestname with respect to the new coloring of $S$ that was caused by the change to $a$. 
Another important aspect is how the algorithm proceeds after rewinding $T$ to $(T^1, \ldots, T^{i'-1})$. We go back to building the $i'$-th layer using the same adding pair $(a',j')$, which we will show still satisfies the adding condition. In resuming the process of creating layer $i'$ again, we will either create a new collapse or a new blocking set for $T^{i'}$. The crucial property that we will establish is that the size of this new blocking set is strictly smaller than the one before collapse. This reduction is what allows us to prove the termination of the algorithm via a lexicographic potential function over the vector of blocking set sizes. 
See Algorithm~\ref{alg:covering-finite-algorithm} for a formal description.

\begin{algorithm}[t]
\caption{\textsc{Polymatroid covering via local search}}\label{alg:covering-finite-algorithm}
\begin{algorithmic}[1]
\Require A subset $S\subsetneq E$, a valid $k$-coloring $S_1\sqcup \cdots \sqcup S_{k}$ of $S$, and an element $h\in E\setminus S$. 
\Ensure A valid $k$-coloring of $S\cup \{h\}$.
\State Initialize empty sequence $T=\emptyset$ with $A(T)=\emptyset$ and $B(T)=\emptyset$. 
\State Initialize $A_j\gets\emptyset$ and $B_j\gets\emptyset$ for all $j\in [k]$.
\State $i\gets 1$.
\While{ True }
\State Find $a\in B(T)\cup \{h\}$ and $j\in [k]$ satisfying \label{line:adding}
$f(a\mid A_j\cup B_j)=f(a)$.
\Comment{Note that $a\notin S_j$.}
\State Let $R\subseteq S_j\setminus B_j$ be the minimal minimizer of the following optimization problem:
\[
\min_{X\subseteq S_j\setminus B_j} \widetilde{f}\big(X\mid \{a\}\cup A_j \cup B_j\big)
\]\label{line:blocking}
\If{$R\neq\emptyset$} \Comment{Build.}\label{line:if/else}
\State Set $T^i\gets (a,j,R)$ with $A(T^i)=a$, $c(T^i)=j$, and $B(T^i)=R$.
\State Update $T\gets (T^1,\dots,T^{i-1},T^i)$ and $A(T)$, $B(T)$ accordingly.
\State Update $A_j\gets A_j\cup \{a\}$, $B_j\gets B_j\cup R$.
\State $i\gets i+1$.
\Else \Comment{Collapse.}
\If{$a=h$} 
\State Update $S_j\gets S_j\cup \{h\}$.
\State Return the coloring $S_1\sqcup \cdots \sqcup S_{k}$ of $S\cup \{h\}$.
\Else 
\State $i'\gets$ the index $i'$ such that $a\in B(T^{i'})$. \label{line:def-i'}
\State $j'\gets c(T^{i'})$, $\{a'\}\gets A(T^{i'})$.\qquad \Comment{Note that $a\in S_{j'}$.}
\State Update $S_{j'}\gets  S_{j'}\setminus \{a\}$, $S_{j}\gets  S_{j}\cup \{a\}$. \qquad \Comment{Recolor $a$ with color $j$.}\label{line:recolor}
\State Update $T\gets T^{<i'}$ \qquad \Comment{Remove all layers from $i'$ onwards.}
\State Update $A(T)\gets \cup_{\ell=1}^{i'-1}A(T^{\ell})$ and $B(T)\gets \cup_{\ell=1}^{i'-1}B(T^{\ell})$. 
\State Update $A_r\gets A^{<i'}_r$ and $B_r\gets B_r^{<i'}$ for all $r\in [k]$.
\State Go to Step~\ref{line:blocking} with $a\gets a'$, $j\gets j'$, and $i\gets i'$. 
\label{line:element-color-pair-after-collapse}
\EndIf
\EndIf
\EndWhile
\end{algorithmic}
\end{algorithm}





We define a valid \bestname in the following:
\begin{definition}\label{def:valid_tree}
Let $S=S_1\sqcup \cdots \sqcup S_{k}$ be a valid $k$-coloring and let $T=(T^1,\dots,T^L)$ be a \bestname.
We say that $T$ is a \emph{valid \bestname} with respect to the coloring $S=S_1\sqcup \cdots \sqcup S_{k}$ if the following holds for all layers $T^i=(a,j,R)\ \forall i\in[L]$.
\begin{enumerate}[label=\textup{(V\arabic*)},leftmargin=3.2em,itemsep=1pt]
\item \label{V1} \textup{(Adding)} $a\in B(T^{<i})\cup\{h\}$ and $f\big(a\mid A^{<i}_{j}\cup B^{<i}_{j}\big)=f(a)$.
\item \label{V3} \textup{(Blocking)}
  $R$ is the minimal minimizer of $\min_{X\subseteq S_j\setminus B_j^{<i}} \widetilde{f}\big(X\mid \{a\}\cup A^{<i}_j\cup B^{<i}_j\big)$ and $R\neq\emptyset$.
\end{enumerate}
\end{definition}
Note that the validity of a sequence is with respect to a coloring because the optimization problem $\min_{X\subseteq S_j\setminus B_j^{<i}} \widetilde{f}\big(X\mid \{a\}\cup A^{<i}_j\cup B^{<i}_j\big)$ has its domain dependent on a color class $S_j$.


We will show that the algorithm maintains a valid coloring $S_1\sqcup  \cdots\sqcup S_{k}$ and a valid \bestname with respect to this valid coloring. The validity of the \bestname after a build step is immediate by definition and because we do not change the coloring in this case. However, we need to justify that after a collapse step, the new \bestname until layer $i'$ remains {\em invariant} with respect to the new color classes. By this, we mean two things about each tuple in the \bestname: (i) the adding pair from any layer before $i'$ continues to satisfy the condition in Step~\ref{line:adding}, and (ii) the set $R$ defined on Step~\ref{line:blocking} with respect to the updated color classes is unchanged. Informally, if we were to find the \bestname from the start until this layer $i'$ with the recolored element eliminated from $S_{j'}$ and added to $S_j$ instead, we would still have a valid \bestname.  We remark that this is the only place we use the fact that in the definitions of adding pair \eqref{eq:a-relative-independence} and blocking set \eqref{eq:def_blocking}, we have $A_j^{<i}\cup B_j^{<i}$ in the condition rather than just $B_j^{<i}$.
The purpose is to guarantee that the recoloring does not cause $a$ to enter the blocking set of an earlier layer whose color was $j$. This is exactly the reason why the algorithm can only prove $(2d-1)\cdot\chi^\circ(f)$ instead of $d\cdot\chi^\circ(f)$ colors; it loses a factor of $2$ by charging $|A^{<i}_j|$ to $|B^{<i}_j|$. The latter has a larger size because whenever an element is added to $A^{<i}_j$, its blocking set is nonempty and added to $B^{<i}_j$. 



In the following subsections, we prove the correctness of the algorithm by proving the following: 
(1) The existence of an adding pair in Step~\ref{line:adding}.
(2) The coloring and \bestname are valid after a build or collapse step. 
(3) The algorithm terminates and returns a valid coloring of $S\cup \{h\}$.




\subsection{Existence of an adding pair}
In this subsection, we prove the existence of a pair of an adding element and a color in Step~\ref{line:adding}, which is essential to argue that the \bestname can be extended. Suppose we already have a valid \bestname $T=(T^1,\ldots, T^{i-1})$ with respect to  a valid coloring $S_1 \sqcup \cdots \sqcup S_{k}$ as in Definition~\ref{def:valid_tree}. We show that one can continue the algorithm by finding an adding pair $(a,j)$ satisfying~\ref{V1} for the next layer $i$. 

The idea is that if such a pair does not exist, then for every $a\in B(T)\cup \{h\}$ and every $j\in [k]$, $a$ is spanned by $A_j\cup B_j$, which means $B(T)\cup \{h\}$ is spanned by $A_j\cup B_j$. In such a case, we show that $|B(T)\cup \{h\}|$ is at most $\chi^\circ(f)$ times the rank $f(A_j\cup B_j)$. 
By property~\ref{V3}, $B_j^t\neq\emptyset$ for every $t<i$ such that its color $c(T^t)=j$; hence, $|A_j|\le |B_j|$ by summing over all such layers. Therefore, 
\begin{align*}
    |B(T)\cup \{h\}|
    &\le \chi^\circ(f)\cdot f(A_j\cup B_j)\\
    &\le d\cdot \chi^\circ(f)\cdot |A_j\cup B_j|\\
    &\le 2d\cdot \chi^\circ(f)\cdot |B_j|.
\end{align*} 
Since $B(T)=\dot\bigcup_{j=1}^{k} B_j$, we would reach a contradiction if $k$ were at least $2d\cdot \chi^\circ(f)$. We expand the argument below and prove a slightly better bound $k=(2d-1)\cdot \chi^\circ(f)-(2d-2)$.

The nonempty blocking sets give the following bound on the rank of the union of adding and blocking sets.

\begin{lemma}\label{lemma:bounded_augmenting_tree}
Suppose $T=(T^1,\ldots, T^{i-1})$ is a valid sequence with respect to the current coloring $S_1 \sqcup \cdots \sqcup S_{k}$. 
Then, for each color $j \in [k]$, $f\big(A^{<i}_j\cup B^{<i}_j\big)\le \sum_{e\in A^{<i}_j\cup B^{<i}_j} f(e)-|A^{<i}_j|$. 
\end{lemma}
\begin{proof}
Fix an arbitrary color $j$ and consider a layer $t<i$ such that $c(T^{t})=j$. Let $\{a''\}=A_j^{t}$ be its adding element. Its blocking set $B_j^{t}\neq\emptyset$ due to~\ref{V3}, where $B_j^{t}$ is the minimal minimizer of $\widetilde{f}\big(X\mid \{a''\}\cup A^{<t}_j\cup B^{<t}_j\big)=\widetilde{f}\big(X\mid A^{\le t}_j\cup B^{<t}_j\big)$. 
Since $\widetilde{f}\big(\emptyset\mid A^{\le t}_j\cup B^{<t}_j\big)=0$, we have $\widetilde{f}\big(B_j^{t}\mid A^{\le t}_j\cup B^{<t}_j\big)<0$ because otherwise $\emptyset$ would be a smaller minimizer. 
Since $f$ takes integer values, it implies
\begin{equation}\label{eq:blocking-dependent}
    f\big(B^{t}_j\mid A_j^{\le t}\cup B_j^{<t}\big)\le \Big(\sum_{e\in B_j^{t}}f(e)\Big) -1.
\end{equation}
Then, since $A^{<i}_j=\cup_{t=1}^{i-1} A_j^t$ and $B^{<i}_j=\cup_{t=1}^{i-1} B_j^t$, 
    \[
    \begin{aligned}
        f\big(A^{<i}_j\cup B^{<i}_j\big)=&\sum_{t=1}^{i-1} f\big(A_j^{t}\cup B_j^{t}\mid A_j^{<t}\cup B_j^{<t}\big)\\
        =&\sum_{t=1}^{i-1} f\big(B_j^{t}\mid A_j^{\le t}\cup B_j^{<t}\big)+f\big(A_j^{t}\mid A_j^{<t}\cup B_j^{<t}\big)\\
        \le&\sum_{t<i\colon c(T^t)=j}  \Big(\sum_{e\in B_j^{t}}f(e)-1+\sum_{e\in A_j^t}f(e)\Big)\\
        =&\sum_{e\in A^{<i}_j\cup B^{<i}_j} f(e)-|A^{<i}_j|,
    \end{aligned}
    \]
    where the inequality follows from \eqref{eq:blocking-dependent}, and the last equality follows from the fact that $|A_j^t|=1$ if and only if $c(T^t)=j$ for every layer $t\in [i-1]$.
\end{proof}

We can now prove that an adding pair always exists.

\begin{lemma}\label{lem:existence-adding-element}
    Suppose $T=(T^1,\ldots, T^{i-1})$ is a valid sequence with respect to the current coloring $S_1 \sqcup \cdots \sqcup S_{k}$, and is attempting to build the $i$-th layer. Then, there exists an adding pair $(a,j)$ satisfying the conditions of Step~\ref{line:adding}. 
\end{lemma}
\begin{proof}
In the $i$-th iteration of the algorithm, $A_j=A_j^{<i}$, $B_j=B_j^{<i}$ for every $j\in [k]$, and we write $B\coloneqq B(T)=\dot\bigcup_{j}B_j$ which is the current blocking set. Recall by~\ref{V1} that $A_j\subseteq B\cup \{h\}$, and by Fact~\ref{fact:color} that $A_j\cap B_j=\emptyset$ for every $j$.

Assume for the sake of contradiction that such a pair does not exist. 
We will derive a bound for each color. 
Fix a color $j\in [k]$ and consider the set $X = A_j \cup B_j\subseteq B\cup \{h\}$. Then, for every $a\in (B\cup \{h\})\setminus X$, $a$ is spanned by $X$, i.e., $f(a)-f(a\mid X)\ge 1$. 
Recall from the definition of $\chi^\circ(f)$ in \eqref{eq:chi} that for the fixed set $X$, we have $\sum_{a\in E} \big(f(a)-f(a\mid X)\big) \le  \chi^\circ(f) \cdot f(X)$. Note that $h \not \in B$.
Then,
\begin{align*}
    &|B|+1-|A_j|-|B_j| \\
    &\quad\le \sum_{a\in (B\cup \{h\})\setminus (A_j\cup B_j)} \big(f(a)-f(a\mid A_j\cup B_j)\big) \tag{$(B\cup \{h\})\setminus (A_j\cup B_j)$ is spanned by $A_j\cup B_j$}\\
    &\quad= \sum_{a\in B\cup \{h\}} \big(f(a)-f(a\mid A_j\cup B_j)\big)-\sum_{a\in A_j\cup B_j} f(a)\\
    &\quad\le \sum_{a\in E} \big(f(a)-f(a\mid A_j\cup B_j)\big)-\sum_{a\in A_j\cup B_j} f(a) \tag{by submodularity}\\
    &\quad\le \chi^\circ(f)\cdot f(A_j\cup B_j)-\sum_{a\in A_j\cup B_j} f(a) \tag{definition of $\chi^\circ(f)$}\\
    &\quad\le \chi^\circ(f) \cdot  \Big( \sum_{a\in A_j\cup B_j}f(a)-|A_j|\Big)-\sum_{a\in A_j\cup B_j} f(a) \tag{by Lemma~\ref{lemma:bounded_augmenting_tree}}\\
    &\quad\le \big(d\cdot (\chi^\circ(f)-1)-\chi^\circ(f)\big) \cdot |A_j|+d\cdot (\chi^\circ(f)-1)\cdot|B_j|.\tag{$f$ is a $d$-polymatroid}
\end{align*}
Rearranging, we obtain that
\[
|B|+1\le \big(d\cdot (\chi^\circ(f)-1)-\chi^\circ(f)+1\big) \cdot |A_j|+\big(d\cdot (\chi^\circ(f)-1)+1\big)\cdot|B_j|\le \big((2d-1)\cdot \chi^\circ(f)-2d+2\big) \cdot |B_j|.
\]
For the second inequality, note that for each layer $t<i$, whenever an element is added to $A^t_j$, its blocking set $B_j^t\neq\emptyset$ due to~\ref{V3}, which implies $|A^t_j|\le |B^t_j|$. Thus, summing over all layers before $i$ by Fact~\ref{fact:disjoint}, $|A_j|= \sum_{t=1}^{i-1}|A_j^t|\le \sum_{t=1}^{i-1}|B^t_j|=|B_j|$.


Summing over all $j\in [k]$, we obtain
\[
k\cdot (|B|+1)\le \big((2d-1)\cdot\chi^\circ(f)-2d+2\big)\cdot \sum_{j=1}^k |B_j|=\big((2d-1)\cdot\chi^\circ(f)-2d+2\big)\cdot|B|,
\]
which is a contradiction since $k=(2d-1)\cdot\chi^\circ(f)-(2d-2)$.
\end{proof}

\subsection{Validity of coloring and \bestname}

We now prove validity of the coloring and the \bestname with respect to the coloring as in Definition~\ref{def:valid_tree} after the build and collapse steps. 

The coloring does not change after the build step, and hence remains valid if it was before. Moreover, after the build step, the newly added layer ensures validity with respect to the coloring by construction according to the definition of validity. Thus, we only have to prove validity of the coloring and the \bestname with respect to  this coloring after a collapse step. 

Suppose that the algorithm has a current valid coloring $S_1 \sqcup\cdots \sqcup S_{k}$,  has built a valid \bestname $T=(T^1,\ldots, T^{i-1})$ with respect to  this coloring, and is attempting to build the $i$-th layer. Let $(a, j)$ be the adding pair chosen in Step~\ref{line:adding} and let $R$ be the minimal minimizer in Step~\ref{line:blocking}.
We assume a collapse step is performed, in which case $R=\emptyset$. 
Let $S_1'\sqcup \cdots  \sqcup S_{k}'$ denote the new coloring, which needs to be proved valid. 
If $a\neq h$, we also need to prove that the collapsed \bestname remains valid. In this case, let $i'$ be the index such that $a\in B(T^{i'})$, $j'=c(T^{i'})$, and let $a'=A(T^{i'})$. 
Then, the collapsed sequence is $(T^1, \ldots, T^{i'-1})$. 

We show the following in this section: 
\begin{enumerate}
    \item The coloring $S_1'\sqcup \cdots\sqcup S_{k}'$ is valid. 
    \item If $a\neq h$, the collapsed sequence $(T^1, \ldots, T^{i'-1})$ is valid with respect to  this coloring.
    \item If $a\neq h$, the adding pair $(a', j')$ on layer $i'$ continues to satisfy the conditions of Step~\ref{line:adding}. 
    \item If $a\neq h$, the recomputed blocking set in Step~\ref{line:blocking} for the adding pair $(a', j')$  after collapse has smaller size than $B(T^{i'})$.
\end{enumerate}
The next lemma shows that an empty blocking set allows the attempted element to be added without violating independence.
\begin{lemma}\label{lemma:nonempty_blocking}
Suppose $T=(T^1,\ldots, T^{i-1})$ is a valid sequence with respect to the current coloring $S_1 \sqcup \cdots \sqcup S_{k}$, and is attempting to build the $i$-th layer. 
Let $(a,j)$ be the adding pair chosen in Step~\ref{line:adding}.
    If the set $R$ defined on Step~\ref{line:blocking} is empty, then $f(a)=f\big(a\mid A^{<i}_j\cup S_j\big)$.
\end{lemma}
\begin{proof}

    We write $A_j=A_j^{<i}$, $B_j=B_j^{<i}$, which are the current adding elements and blocking sets of color $j$. Assume that $R=\emptyset$. 
    Since $R$ is a minimizer of $\min_{X\subseteq S_j\setminus B_j}\widetilde{f}(X\mid \{a\}\cup A_j\cup B_j)$, we have $\widetilde{f}(X\mid \{a\}\cup A_j\cup B_j)\ge \widetilde{f}(\emptyset \mid \{a\}\cup A_j\cup B_j)=0$ for every $X\subseteq S_j\setminus B_j$. In particular, $\widetilde{f}(S_j\setminus B_j\mid \{a\}\cup A_j\cup B_j)\ge 0$. Equivalently,
    \begin{equation}\label{eq:nonempty_R}
        f(S_j\setminus B_j\mid \{a\}\cup A_j\cup B_j)\ge \sum_{e\in S_j\setminus B_j} f(e).
    \end{equation}
    Therefore,
    \[
    \begin{aligned}
    f(a\mid A_j\cup S_j) & = f(\{a\}\cup S_j\setminus B_j\mid A_j\cup B_j)-f(S_j\setminus B_j\mid A_j\cup B_j)\\
    & =f(S_j\setminus B_j\mid \{a\}\cup A_j\cup B_j)+f(a\mid A_j\cup B_j)-f(S_j\setminus B_j\mid A_j\cup B_j)\\
    & \ge \sum_{e\in S_j\setminus B_j} f(e)+f(a)-\sum_{e\in S_j\setminus B_j}f(e)\\
    &= f(a),
    \end{aligned}
    \]
    where the inequality is due to \eqref{eq:nonempty_R} for the first term, the condition of adding element $a$ (line~\ref{line:adding}) for the second term, and submodularity for the last term. Again by submodularity, the inequality above implies $f(a)=f(a\mid A_j\cup S_j)$.
\end{proof}

\begin{corollary}\label{cor:validity_color}
    The coloring $S_1'\sqcup \cdots \sqcup S'_{k}$ is valid.
\end{corollary}
\begin{proof}
    In a collapse step, the algorithm adds $a$ to $S_j$ and, if $a\neq h$, removes it from $S_{j'}$. The color class that loses an element remains independent. Therefore, we only need to show that $S_j'=S_j\cup \{a\}$ is independent. 
    To see this, the collapse condition $R=\emptyset$ and Lemma~\ref{lemma:nonempty_blocking} implies $f(a)=f\big(a\mid A^{<i}_j\cup S_j\big)\le f(a\mid S_j)$. Therefore, $S_j'$ is independent.
\end{proof}
We assume below that $a\neq h$ and prove the validity of the collapsed sequence.
\begin{lemma}\label{lemma:invariant-blocking-set}
    The \bestname $(T^1,\ldots, T^{i'-1})$ is valid with respect to  the coloring $S_1'\sqcup  \cdots \sqcup S'_{k}$. 
\end{lemma}
\begin{proof}
We note that only one of the validity properties of the \bestname depends on the color classes: namely property~\ref{V3}. We prove this property now. 
Firstly, we observe that when we collapse by recoloring $a$, only two color classes change, namely $S_{j'}$ and $S_{j}$. 
We first address the layers $t$ with $c(T^t)=j'$. We recall that $S_{j'}'=S_{j'}\setminus \{a\}$. 
\begin{claim}\label{claim:stability_doner}
    For every layer $t<i'$ with color $c(T^t)=j'$, its blocking set $B^t_{j'}$ is the minimal minimizer of $\min_{X\subseteq S'_{j'}\setminus B_{j'}^{<t}} \widetilde{f}\big(X\mid A_{j'}^{\le t}\cup B_{j'}^{<t}\big)$.
\end{claim}
\begin{claimproof}
Consider a layer $t<i'$ such that $c(T^{t})=j'$. Let $R\coloneqq B_{j'}^t$, which is the minimal minimizer of $\min_{X\subseteq S_{j'}\setminus B^{<t}_{j'}}\widetilde{f}\big(X\mid A_{j'}^{\le t}\cup B_{j'}^{<t}\big)$.
By the definition of $i'$ (line~\ref{line:def-i'}), $a$ belongs to the blocking set of layer $i'$. Therefore, $a\notin R$ as $R$ is the blocking set of layer $t$ and blocking sets are disjoint across layers due to Fact~\ref{fact:disjoint}. 
Therefore, $R\subseteq S_{j'}\setminus B^{<t}_{j'}\setminus \{a\}=S_{j'}'\setminus B^{<t}_{j'}$ remains feasible for the optimization problem $\min_{X\subseteq S'_{j'}\setminus B^{<t}_{j'}}\widetilde{f}\big(X\mid A_{j'}^{\le t}\cup B_{j'}^{<t}\big)$, which has a smaller domain. 
Hence, $R$ remains the minimal minimizer of $\min_{X\subseteq S'_{j'}\setminus B^{<t}_{j'}}\widetilde{f}\big(X\mid A_{j'}^{\le t}\cup B_{j'}^{<t}\big)$ as required.
\end{claimproof}

Next, we address the layers $t$ with $c(T^t)=j$. We recall that $S_{j}'=S_{j}\cup \{a\}$. 
\begin{claim}\label{claim:stability_receiver}
    For every layer $t<i'$ with color $c(T^t)=j$, its blocking set $B^t_{j}$ is the minimal minimizer of $\min_{X\subseteq S'_{j}\setminus B_{j}^{<t}} \widetilde{f}\big(X\mid A_{j}^{\le t}\cup B_{j}^{<t}\big)$.
\end{claim}
\begin{claimproof}
    Consider a layer $t<i'$ such that $c(T^{t})=j$.
    Let $R\coloneqq B_j^t$ be the original blocking set of layer $t$, which is the minimal minimizer of $\min_{X\subseteq S_j\setminus B^{<t}_j}\widetilde{f}\big(X\mid A_{j}^{\le t}\cup B_{j}^{<t}\big)$. Denote by $R'$ the minimal minimizer of $\min_{X\subseteq S'_j\setminus B^{<t}_j}\widetilde{f}\big(X\mid A_{j}^{\le t}\cup B_{j}^{<t}\big)$ with respect to the updated color class $S'_j$. 
    
    We claim that $R=R'$. To this end, it suffices to show that $a\notin R'$, because this implies $R'$ is also the minimal minimizer of $\widetilde{f}\big(\cdot \mid A_j^{\le t}\cup B_j^{<t}\big)$ on the smaller domain $S'_j\setminus B^{<t}_j\setminus \{a\}=S_j\setminus B^{<t}_j$, and then $R'=R$ by Lemma~\ref{lemma:unique-minimal}. Assume for the sake of contradiction that $a\in R'$.
Then,     
\[
    \begin{aligned}
        \widetilde{f}\big(R' \mid A_j^{\le t}\cup B_j^{<t}\big)- \widetilde{f}\big( (R'\setminus \{a\}) \mid A_j^{\le t}\cup B_j^{<t}\big)
        &= \widetilde{f}\big(a \mid (R'\setminus \{a\})\cup A_j^{\le t}\cup B_j^{<t}\big)\\
        &\ge \widetilde{f}\big(a \mid A^{\le t}_j\cup S_j\big)\\
        &= f\big(a\mid A^{\le t}_j\cup S_j\big)-f(a)\\
        &\ge f\big(a\mid A^{<i}_j\cup S_j\big)-f(a)\\
        &= 0.
    \end{aligned}
    \]
Here, the first equality follows from the fact that $a\in R'$. The first inequality follows from the fact that $R'\setminus \{a\},\ B_j^{<t}\subseteq S_j$ and submodularity of $\widetilde{f}$. The second equality holds because Facts~\ref{fact:color} and~\ref{fact:disjoint} imply that $a\notin A_j^{\le t}\cup S_j$. 
The last inequality follows from the fact that $t<i$ and submodularity. The last equality follows from Lemma~\ref{lemma:nonempty_blocking}, since the blocking set at the collapse step is empty. 
This contradicts the minimality of $R'$, and therefore $a\notin R'$, as needed.
\end{claimproof}

We now complete the proof of the lemma by showing that adding elements and blocking sets prior to layer $i'$ are invariant. We prove by induction on the layers. 
In the base case, $A_j^{<1}=B_j^{<1}=\emptyset$ for every $j\in [k]$, and thus invariant. 
Consider an arbitrary layer $1\le t<i'$. Let $a''$ be its adding element and $r=c(T^t)$ be its color. By the induction hypothesis, $A_r^{<t}$ and $B_r^{<t}$ are invariant. Thus, $a''$ remains satisfying~\ref{V1}, i.e., $a''\in B\big(T^{<t}\big)\cup \{h\}$ and $f\big(a''\mid A_r^{<t}\cup B_r^{<t}\big)=f(a'')$. Thus, the optimization in Step~\ref{line:blocking} has the same objective function $\widetilde{f}\big(X\mid \{a''\}\cup A_r^{<t}\cup B_r^{<t}\big)$ as before. If $r\notin \{j,j'\}$, then the optimization also has the same domain $S_r\setminus B_r^{<t}$ as before, and thus the same minimal minimizer $B_r^t$. If $r\in \{j,j'\}$, then by Claims~\ref{claim:stability_doner} and~\ref{claim:stability_receiver}, the optimization has the minimal minimizer $B_r^t$ as well. Therefore, $A_r^{\le t}$ and $B_r^{\le t}$ are invariant. This completes the proof.
\end{proof}

The validity of the collapsed sequence also ensures that the adding pair from the first discarded layer can be used again.

\begin{corollary}\label{cor:valid_layer_i'}
    The adding pair $(a',j')$ satisfies the conditions of Step~\ref{line:adding} with respect to the collapsed sequence. 
\end{corollary}

\begin{proof}
    It follows from Lemma~\ref{lemma:invariant-blocking-set} that the \bestname prior to layer $i'$ is invariant; in particular, $A_{j'}^{<i'}$ and $B_{j'}^{<i'}$ are invariant. Therefore, the pair $(a',j')$ continues to satisfy $a'\in B(T^{<i'})\cup \{h\}$ and $f\big(a'|A_{j'}^{<i'}\cup B_{j'}^{<i'}\big)=f(a')$, as required by Step~\ref{line:adding}.
\end{proof}


It remains to show that the blocking set strictly decreases when this layer is rebuilt.

\begin{lemma}\label{lemma:reduction-blocking-set-contraction}
    The recomputed blocking set in Step~\ref{line:blocking} for the adding pair $(a', j')$ after the collapse step has size smaller than $|B(T^{i'})|$.
\end{lemma}
\begin{proof}
    Denote by $R'$ the recomputed blocking set, which is the minimal minimizer of $\min_{X\subseteq S'_{j'}\setminus B_{j'}^{<i'}} \widetilde{f}\big(X\mid A_{j'}^{\le i'}\cup B_{j'}^{<i'}\big)$ for $S'_{j'}=S_{j'}\setminus \{a\}$ being the updated color class. 
    Denote by $R\coloneqq B(T^{i'})=B^{i'}_{j'}$ the original blocking set, which is the minimal minimizer of $\min_{X\subseteq S_{j'}\setminus B_{j'}^{<i'}} \widetilde{f}\big(X\mid A_{j'}^{\le i'}\cup B_{j'}^{<i'}\big)$. Lemma~\ref{lemma:invariant-blocking-set} and Corollary~\ref{cor:valid_layer_i'} justify that $A_{j'}^{\le i'}\cup B_{j'}^{<i'}$ are invariant, and thus the two optimization problems have the same objective function.

    We claim that $R'\subseteq R\setminus \{a\}$, which suffices to prove the statement by noting that $a\in R$. Since $a\notin S_{j'}'$, by definition $a\not\in R'$.
    Then,
    \[
    \begin{aligned}
        \widetilde{f}\big(R\mid A_{j'}^{\le i'}\cup B_{j'}^{<i'}\big)+\widetilde{f}\big(R'\mid A_{j'}^{\le i'}\cup B_{j'}^{<i'}\big)
        \ge& \widetilde{f}\big(R\cap R'\mid A_{j'}^{\le i'}\cup B_{j'}^{<i'}\big)+\widetilde{f}\big(R\cup R'\mid A_{j'}^{\le i'}\cup B_{j'}^{<i'}\big)\\
        \ge& \widetilde{f}\big(R\cap R'\mid A_{j'}^{\le i'}\cup B_{j'}^{<i'}\big)+\widetilde{f}\big(R\mid A_{j'}^{\le i'}\cup B_{j'}^{<i'}\big).
    \end{aligned}
    \]
    Here, the first inequality follows from submodularity of $\widetilde{f}$. The second inequality follows from the facts that $R\in \arg\min_{X\subseteq S_{j'}\setminus B^{<i'}_{j'}}\widetilde{f}\big(X\mid A_{j'}^{\le i'}\cup B_{j'}^{<i'}\big)$ while $R\cup R'\subseteq S_{j'}\setminus B^{<i'}_{j'}$ and is a candidate for $X$ in the definition. 
    
    The above inequality implies $\widetilde{f}\big(R'\mid A_{j'}^{\le i'}\cup B_{j'}^{<i'}\big)\ge \widetilde{f}\big(R\cap R'\mid A_{j'}^{\le i'}\cup B_{j'}^{<i'}\big)$. By the minimality of $R'$, we have $R'=R\cap R'\subseteq R\setminus \{a\}$. 
\end{proof}

\subsection{Termination}
The following is a direct corollary of the validity of the recoloring from Corollary~\ref{cor:validity_color}.
\begin{corollary}\label{cor:correct_color}
    The algorithm returns a valid $k$-coloring of $S\cup \{h\}$ upon termination.
\end{corollary}
\begin{proof}
    The algorithm starts with a valid $k$-coloring and only updates it in a collapse step, which retains validity due to Corollary~\ref{cor:validity_color}. The algorithm only terminates when a collapse happens and $a=h$, which guarantees that $h$ is colored along with $S$. 
\end{proof}

Finally, we prove the algorithm terminates. For this, we consider the ordered vector of the blocking set sizes in the layers of the \bestname padded with infinite entries of infinity to initialize a ``clock'' that counts down lexicographically. By Lemma~\ref{lemma:reduction-blocking-set-contraction}, if a collapsing step is performed, the size of the blocking set of an earlier layer $i'$ decreases, decrementing the clock lexicographically. The building step adds another entry to the vector, but it changes infinity entries to a finite number at the corresponding position, and hence, also decrements the clock. We formalize this next.

\begin{lemma}\label{lemma:termination}
    The algorithm terminates in $2^{|E|}$ iterations of the while-loop.
\end{lemma}
\begin{proof}
    Let $B^t\coloneqq B(T^t)$ for each $t$. For the current \bestname with $i-1$ layers, consider the vector $(|B^1|,\ldots, |B^{i-1}|,\infty,\ldots)$, where we pad the vector with $\infty$ entries up to length $|E|$. We argue that every iteration $i$ decreases this vector lexicographically. If a building step is performed, then we decrease the $i$-th entry from $\infty$ to $|B^i|$. A collapse step may trigger further collapses while earlier layers are rebuilt. When rebuilding succeeds at a layer $i''<i$, the size of its blocking set decreases by Lemma~\ref{lemma:reduction-blocking-set-contraction}, while the preceding blocking sets remain unchanged by Lemma~\ref{lemma:invariant-blocking-set}. Even though we add the padded $\infty$'s after $i''$, this still decreases the vector lexicographically. As the blocking edges are disjoint by definition and nonempty by~\ref{V3}, and their sizes sum up to $|B|\le |E|$, there are at most $2^{|E|}$ such vectors. The algorithm terminates in $2^{|E|}$ iterations.
\end{proof}

We are now ready to prove Theorem~\ref{thm:color-new-element}.

\begin{proof}[Proof of Theorem~\ref{thm:color-new-element}]
    By Lemma~\ref{lem:existence-adding-element}, an adding pair exists at each iteration. Corollary~\ref{cor:validity_color} and Lemma~\ref{lemma:invariant-blocking-set} show validity after a collapse, while Corollary~\ref{cor:valid_layer_i'} and Lemma~\ref{lemma:reduction-blocking-set-contraction} justify resuming the algorithm. Finally, Lemma~\ref{lemma:termination} guarantees termination, and Corollary~\ref{cor:correct_color} gives the required coloring.
\end{proof}
\section{Polynomial-time algorithm via push-relabel}
\label{sec:polytime}

The procedure in the previous section may take exponentially many steps. In this section, we give a polynomial-time algorithm based on a push-relabel approach. The analysis uses a potential function that records the history of the color classes.


The algorithm is inspired by the push-relabel algorithm of Frank and Miklós~\cite{frank2012simple} for matroids and submodular flows. Each element $e\in E$ has a positive integer level $p(e)$, initially equal to $1$. For $X\subseteq E$, we write $p(X)\coloneqq\sum_{e\in X}p(e)$. 
The algorithm maintains a partial coloring of the elements $E$ which are specified by independent sets $S_1,\dots,S_k$, initially all empty, where $k\geq (4d-2)\cdot\chi^\circ(f)$.
As long as there is an uncolored element $a$, the algorithm 
tries to add it to a color class $S_j$, by potentially removing current elements in order to maintain independence. Unlike in the augmenting procedure of the previous section, we perform such an exchange immediately if it increases the total level of the colored elements by a large amount. 

Hence, our goal is to find an updated color class containing $a$, that is independent, as well as having a large total level. To achieve this, we greedily scan elements from $S_j$ in decreasing levels, and pick a maximal independent set containing $a$. The remaining elements $B$ form the \textit{blocking set} for $a$. The attempt succeeds if $p(a)\ge 2\cdot p(B)$, in which case a \emph{push} step is performed; note that elements in $B$ become uncolored if this succeeds. The element $a$ does not get added to $S_j$ if $p(a) < 2\cdot p(B)$. The algorithm tries all colors for $a$ in order until it either gets pushed into some color class $S_j$, or none of the colors work and in this case, a \textit{relabel} step is performed, where we increase the level of $a$ by one. 
Each iteration of the while-loop ends with either a push or a relabel, and the algorithm stops when all elements have been colored. 
For a formal description, see Algorithm~\ref{alg:push-relabel}.

We will prove that the algorithm terminates in $2\cdot |E|^2$ iterations if 
$k\geq (4d-2)\cdot\chi^\circ(f)$. For every $T\subseteq E$ with $f(T)>0$, monotonicity gives $f(e)-f(e\mid T)\le f(T)$ for each $e\in E$; hence $\chi^\circ(f)\le |E|$. The description of the algorithm assumes that $\chi^\circ(f)$ is known so that we can choose $k$ appropriately. However, this is not needed: we can binary-search over $t\in[|E|]$, running the algorithm with $k=(4d-2)\cdot t$ and aborting each trial after $2\cdot|E|^2$ push or relabel operations. If $k\ge |E|$, we simply use the singleton coloring. As shown below, every trial with $t\ge\chi^\circ(f)$ succeeds, yielding the claimed polynomial run-time.

\begin{algorithm}[t]
\caption{\textsc{Polymatroid covering via push-relabel}}\label{alg:push-relabel}
\begin{algorithmic}[1]
\Require A $d$-polymatroid $f\colon 2^E\rightarrow \Z$ and $k\geq (4d-2)\cdot \chi^\circ(f)$. 
\Ensure A valid $k$-coloring $E=S_1\sqcup \cdots \sqcup S_{k}$.
\State Initialize $S_j\gets\emptyset$ for every $j\in[k]$.
\State Initialize levels $p\colon E\rightarrow \Z_{>0}$ with $p(e)=1$ for every $e\in E$.
\While{there exists an uncolored element $a$}
    \For{$j=1,\ldots, k$}\Comment{Attempt element $a$ with color $j$}
        \State $T\gets \{a\}$.
        \State Order $S_j=\{e_1,\ldots,e_m\}$ so that $p(e_1)\ge \cdots \ge p(e_m)$, breaking ties arbitrarily.
        \For{$i=1,\ldots, m$}
            \If{$T\cup \{e_i\}\in \cI_f$}
             \State $T\gets T\cup \{e_i\}$.
            \EndIf
        \EndFor
        \State $B\gets S_j\setminus T$. \label{line:blocking_push}\Comment{$B$ is the blocking set for attempted element $a$ with color $j$}
        \If{$p(a)\ge 2\cdot p(B)$}\Comment{Push}\label{line:push_condition}
            \State $S_j\gets T$ and \textbf{break}
        \EndIf
    \EndFor
    \If{$a$ is uncolored} \Comment{Relabel}
        \State  $p(a)\gets p(a)+1$.
    \EndIf
\EndWhile
\State \Return the $k$-coloring $E=S_1\sqcup \cdots \sqcup S_{k}$.
\end{algorithmic}
\end{algorithm}

Each push replaces one color class by an independent set, so the algorithm maintains the invariant that all color classes are independent, i.e., $S_j\in \mathcal{I}_f$ for every $j\in [k]$. 
It remains to prove that the algorithm terminates in polynomial time. 
Let $n\coloneqq |E|$, $P\coloneqq p(E)$ the total level of all elements, and $C\coloneqq\sum_{j=1}^{k}p(S_j)$ the total level of all \emph{colored} elements. 
Then, $P-C$ is the total level of the \emph{uncolored} elements. 
We will keep track of various quantities related to the levels and prove several invariants about them. This means that if the invariant holds at the start of an iteration of the while loop, then it will hold at the start of the next iteration after a push or relabel operation. To avoid notational overhead, we will not explicitly index the level values by iteration count. 


We prove the following statement to show termination and bound the run-time.

\begin{theorem}\label{thm:bound_uncolored}
The algorithm maintains the invariant that $P-C\le n$. Moreover, the algorithm performs at most $n^2$ pushes and at most $n^2$ relabels.
\end{theorem}


Each attempt of an element $a$ with a color class $j$ consists of sorting at most $n$ elements and a greedy scan using value-oracle calls to test independence. Since each iteration of the while-loop examines at most $k$ color classes and ends with either a push or a relabel, \cref{thm:bound_uncolored} implies that the algorithm runs in polynomial time.

To prove \cref{thm:bound_uncolored}, we will consider a potential function $\Phi$. 
For $j\in[k]$ and $t\in\Z_{\geq 0}$, we track the history of membership in color class $j$ via the following set: 
\[
H_j\coloneqq\{e\in E\colon e\text{ was pushed into }S_j \text{ during the execution of the algorithm}\},
\]
and its super-level set
\[H_j^{>t}\coloneqq\{e\in H_j\colon e \text{ was pushed into }S_j \text{ at level }p(e)>t\}.
\]
We emphasize that an element remains in $H_j^{>t}$ even if it is later removed from $S_j$. We define the potential
\[
    \Phi\coloneqq\sum_{j=1}^{k}\sum_{t=0}^{\infty}f(H_j^{>t}).
\]
Note that the potential can only increase with each push or relabel operation.
Let $R$ denote the set of elements that have been relabeled at least once. 
We will upper bound $\Phi$ by focusing on pushes and lower bound $\Phi$ by focusing on relabels as below. 


\begin{restatable}{lemma}{upperb}\label{lem:potential-bounds-upper}
$\Phi \le (2d-1)\cdot C$.
\end{restatable}

\begin{restatable}{lemma}{lowerb}\label{lem:potential-bounds-lower}
$(2d-1)\cdot \sum_{a\in R}p(a)\le \Phi$.
\end{restatable}

We first derive Theorem~\ref{thm:bound_uncolored} from these two lemmas, and then prove them in the following subsections.

\begin{proof}[Proof of \cref{thm:bound_uncolored}]
By \cref{lem:potential-bounds-upper,lem:potential-bounds-lower}, we obtain
\[
    (2d-1)\cdot \sum_{a\in R}p(a)\le \Phi\le (2d-1)\cdot C,
\]
and hence $\sum_{a\in R}p(a)\le C$. Therefore,
\[
    P=\sum_{a\in R}p(a)+(n-|R|)\le C+n,
\]
which implies $P-C\le n$.

We recall that $P-C$ is the sum of the levels of uncolored elements. Since $P-C\le n$, it follows that every uncolored element has level at most $n$. We now show that every colored element also has level at most $n$: 
indeed, consider a colored element; it is uncolored immediately before its last push, and by the preceding argument for uncolored elements, it follows that its level is at most $n$ before that last push; its level does not change while it remains colored and hence, its level is at most $n$. Thus, every element has level at most $n$ and consequently, $P\le n^2$ and $C\le P\le n^2$. 
A push does not change $P$ and increases $C$ by $p(a)-p(B)\ge p(a)/2>0$, and hence, by integrality of levels, increases $C$ by at least $1$. A relabel does not change $C$ and increases $P$ by $1$. Therefore, the number of pushes is at most $C\le n^2$, and the number of relabels is at most $P\le n^2$.
\end{proof}
To prove the upper and lower bounds on the potential given in Lemmas~\ref{lem:potential-bounds-upper} and~\ref{lem:potential-bounds-lower}, we need the following lemma. 

\begin{lemma}\label{lem:upper_bound_blocking}
    Consider an attempt to insert $a$ into $S_j$, and let $B$ be the blocking set in Step~\ref{line:blocking_push}. Let $p$ denote the current levels and 
    $S_j^{>t}\coloneqq\{e\in S_j\colon p(e)>t\}$. Then, 
    \begin{equation*}
        p(B)\le \sum_{t=0}^\infty \left(f(a)-f(a\,|\,S_j^{>t})\right).
    \end{equation*} 
\end{lemma}
\begin{proof}
Let us order the set $S_j=\{e_1,\ldots,e_m\}$ such that $p(e_1)\ge \cdots\ge p(e_m)\ge p(e_{m+1})\coloneqq 0$. Then, for every $e_i\in B$,
\[
    f(e_i)>f\left(e_i\,|\,\{a\}\cup (\{e_1,\ldots, e_{i-1}\}\setminus B)\right)\ge f\left(e_i\,|\,\{a\}\cup \{e_1,\ldots, e_{i-1}\}\right),
\]
where the first inequality follows from the fact that $e_i$ is not selected by the greedy algorithm in Steps 7--10, and the second inequality follows from submodularity. Since $f$ is integer-valued, this implies $f(e_i)-f(e_i\,|\,\{a\}\cup\{e_1,\ldots,e_{i-1}\})\ge 1$ for every $e_i\in B$. Since $S_j$ is independent, we have $f(e_i)=f(e_i\,|\,\{e_1,\ldots,e_{i-1}\})$ for every $i$. Therefore,
\begin{align*}
    p(B)
    \le& \sum_{i=1}^m p(e_i)\cdot \big(f(e_i)-f(e_i\,|\,\{a\}\cup\{e_1,\ldots, e_{i-1}\})\big)\\
    =&\sum_{i=1}^m p(e_i)\cdot \big(f(e_i\,|\, \{e_1,\ldots, e_{i-1}\})-f(e_i\,|\, \{a\}\cup\{e_1,\ldots, e_{i-1}\})\big)\\
    =&\sum_{i=1}^m p(e_i)\cdot \big(f(a\,|\, \{e_1,\ldots, e_{i-1}\})-f(a\,|\, \{e_1,\ldots, e_{i}\})\big)\\
    =&\sum_{i=1}^m (p(e_i)-p(e_{i+1}))\cdot \big(f(a)-f(a\,|\, \{e_1,\ldots, e_{i}\})\big)\\
    =& \sum_{t=0}^\infty  \big(f(a)-f(a\,|\, S_j^{>t})\big).
\end{align*}

\end{proof}

\subsection{Upper bound on the potential}

We prove the upper bound in Lemma~\ref{lem:potential-bounds-upper} by bounding the potential increase during a single push.


\begin{lemma}\label{lem:push_increase_potential}
    Consider a push that inserts an element $a$ into color class $S_j$, with blocking set $B$, and let $p$ denote the levels immediately before the push. Then, the increase in $\Phi$ is at most $d\cdot p(a)-p(B)$.
\end{lemma}
\begin{proof}
    Let $S_j$ be the color class immediately before the push, and write $S_j^{>t}\coloneqq\{e\in S_j\colon p(e)>t\}$.
    By the definition of $H_j^{>t}$, an attempting element $a$ for color class $j$ can increase $f\big(H_j^{>t}\big)$ only for $0\leq t<p(a)$. Therefore, the increase of $\Phi$ caused by the push event is at most
    \[
        \sum_{t=0}^{p(a)-1}f\big(a\,|\, H_j^{>t}\big)\leq \sum_{t=0}^{p(a)-1}f\big(a\,|\, S_j^{>t}\big),
    \]
    where the inequality follows from the fact that $S_j^{>t}\subseteq H_j^{>t}$ and submodularity of $f$. 

    We first show that $f(a)=f\big(a\,|\, S_j^{>t}\big)$ for every $t\ge p(a)$. Suppose not. Let $t\ge p(a)$ such that $f(a)>f\big(a\,|\, S_j^{>t}\big)$. Let $S_j=\{e_1,\ldots,e_m\}$, where $p(e_1)\ge \cdots\ge p(e_m)$, and pick the smallest $i$ such that $f(a)>f(a\,|\, \{e_1,\ldots,e_i\})$. Then, $p(e_i)>t\ge p(a)$. By the minimality of $i$, the set $\{a,e_1,\ldots,e_{i-1}\}$ is independent, so the greedy algorithm in Steps 6-9 selects $T\coloneqq \{a,e_1,\ldots,e_{i-1}\}$. On the other hand, $\{a,e_1,\ldots,e_i\}$ is dependent, so $e_i$ is not selected by the algorithm and hence, $e_i\in B$. Therefore, $p(B)\ge p(e_i)>p(a)$,  contradicting the push condition on line~\ref{line:push_condition}.

    Thus, we have
    \[
        \sum_{t=0}^\infty \big(f(a)-f(a\,|\, S_j^{>t})\big)=\sum_{t=0}^{p(a)-1}\big(f(a)-f(a\,|\, S_j^{>t})\big).
    \]
    Hence, 
    \begin{align*}
        \sum_{t=0}^{p(a)-1}f(a\,|\, H_j^{>t})
        &\le \sum_{t=0}^{p(a)-1}f(a\,|\, S_j^{>t})\\
        &= \sum_{t=0}^{p(a)-1} f(a) - \sum_{t=0}^\infty \big(f(a)-f(a\,|\, S_j^{>t})\big)\\
        &=p(a)\cdot f(a) - \sum_{t=0}^\infty \big(f(a)-f(a\,|\, S_j^{>t})\big)\\
        &\le p(a)\cdot f(a)-p(B)\\
        &\le d\cdot p(a)-p(B),
    \end{align*}
    where the penultimate inequality is by \cref{lem:upper_bound_blocking}. 
\end{proof}




The upper bound now follows directly from Lemma~\ref{lem:push_increase_potential} and the push condition. We restate and prove it now. 

\upperb*
\begin{proof}
Consider a push of $a$ into $S_j$, with blocking set $B$, and let $p$ denote the levels immediately before the push. Write $\Delta\Phi$ and $\Delta C$ for the changes in the two quantities. By Lemma~\ref{lem:push_increase_potential} and the push condition
$p(a)\ge 2\cdot p(B)$, we have
\begin{align*}
    \Delta\Phi
    &\le d\cdot p(a)-p(B)\\
    &= d\cdot \big(p(a)-p(B)\big)+(d-1)\cdot p(B)\\
    &\le (2d-1)\cdot \big(p(a)-p(B)\big)\\
    &= (2d-1)\cdot \Delta C.
\end{align*}
Since $\Phi$ and $C$ are initially zero and neither changes during a relabel step, summing over all pushes gives $\Phi\le(2d-1)\cdot C$.
\end{proof}

\subsection{Lower bound on the potential}

We restate and prove Lemma~\ref{lem:potential-bounds-lower}. The proof is by considering the unsuccessful push attempts preceding the most recent relabeling of each element in the set $R$ of elements that have been relabeled at least once.



\lowerb*
\begin{proof}
Fix a stage of the algorithm. For each $a\in R$, consider its most recent relabeling and let $p_a$ denote the level function immediately before that relabeling; $p$ denotes the current level function. The unsuccessful push attempts preceding this relabeling examine every color $j\in[k]$ without changing the levels. Since $a$ has not been relabeled subsequently, $p_a(a)=p(a)-1$. 
For each $j\in[k]$, let $S_j(a)$ be the color class at the time of this attempt, let 
\[
S_j^{>t}(a)\coloneqq\{e\in S_j(a)\colon p_a(e)>t\},
\]
and let $B_j(a)$ be the blocking set in the attempt to push $a$ into color class $j$. The relabel condition implies that $p(a)-1=p_a(a)<2\cdot p_a(B_j(a))$ and hence, by integrality of the levels, $p(a)\le 2\cdot p_a(B_j(a))$.

Every element of $S_j^{>t}(a)$ was pushed into color $j$ at a level greater than $t$, so $S_j^{>t}(a)\subseteq H_j^{>t}$. Therefore,
\begin{align*}
    \Phi=
    &\sum_{j=1}^{k}\sum_{t=0}^\infty f\big(H_j^{>t}\big)\\
    \ge& \frac{1}{\chi^\circ(f)}\cdot \sum_{j=1}^{k}\sum_{t=0}^\infty\sum_{a\in R}\big(f(a)-f(a\,|\, H_j^{>t})\big)\\
    \ge& \frac{1}{\chi^\circ(f)}\cdot \sum_{j=1}^{k}\sum_{a\in R}\sum_{t=0}^\infty\big(f(a)-f(a\,|\, S_j^{>t}(a))\big)\\
    \ge& \frac{1}{\chi^\circ(f)}\cdot \sum_{j=1}^{k}\sum_{a\in R}p_a(B_j(a))\\
    \ge& \frac{1}{\chi^\circ(f)}\cdot \sum_{j=1}^{k}\sum_{a\in R}\frac{p(a)}{2}\\
    \geq&(2d-1)\cdot \sum_{a\in R}p(a).
\end{align*}
For the first inequality, apply the definition of $\chi^\circ(f)$ to each $H_j^{>t}$ and restrict the sum to $a\in R$; the omitted terms are nonnegative by submodularity. The same bound holds when $f\big(H_j^{>t}\big)=0$, since then all these terms vanish. The second inequality follows from $S_j^{>t}(a)\subseteq H_j^{>t}$ and submodularity, the third from Lemma~\ref{lem:upper_bound_blocking}, and the fourth from $p(a)\le 2\cdot p_a(B_j(a))$. The final inequality uses $k\ge(4d-2)\cdot \chi^\circ(f)$.
\end{proof}

\section{Polynomial-time packing of generators} 
\label{sec:generators}
We prove \cref{thm:packing} in this section. For a polymatroid $f$, we recall that a subset $B\subseteq E$ is a generator if $f(B)=f(E)$. The idea of the proof is to consider the induced matroid $\cM_f$ of the polymatroid whose rank function is given in \Cref{lemma:rank_induced}. We then pack a maximum number of disjoint bases in $\cM_f$, which are generators of $f$ by \Cref{lemma:base_generator}. 

\packing*



\begin{proof}
    Set $q\coloneqq\lfloor\kappa^\circ(f)/d\rfloor$. If $q=0$, there is nothing to prove, so assume that $q\geq 1$. In particular, $\kappa^\circ(f)\geq d$.


    Let $\cM_f$ be the induced matroid of $f$. We show below that $\cM_f$ admits at least $q$ disjoint bases, which combined with \Cref{lemma:base_generator} implies the theorem. To see this, we need to verify \eqref{eq:baspack}. Fix $S\subseteq E$, and let $T\subseteq S$ attain the minimum in \eqref{eq:polymatroidmatroid}. If $f(T)=f(E)$, then $r_f(S)=r_f(E)$ and \eqref{eq:baspack} is immediate. Otherwise, suppose $f(T)<f(E)$. Since $f(e\,|\, T)=0$ for $e\in T$ and $f(e\,|\,T)\leq f(e)\leq d$ for $e\in E\setminus T$, it follows from the definition of $\kappa^\circ(f)$ in \eqref{eq:kappa} that
    \[
        |E\setminus T|\geq\frac{\kappa^\circ(f)}{d}\cdot  \big(f(E)-f(T)\big).
    \]
    Since $r_f(E)\le f(E)$ and $r_f(S)=f(T)+|S\setminus T|$, we have
    \begin{align*}
        r_f(E)-r_f(S)
        &\le f(E)-f(T)-|S\setminus T|\\
        &\leq d \cdot \frac{|E\setminus T|}{\kappa^\circ(f)}-|S\setminus T|\\
        &\leq d \cdot \frac{|E\setminus S|+|S\setminus T|}{\kappa^\circ(f)}-|S\setminus T|\\
        &\leq d  \cdot \frac{|E\setminus S|}{\kappa^\circ(f)},
    \end{align*}
    where the last inequality follows from the fact that $\kappa^\circ(f)\ge d$. 
    That is, 
    \[
        |E\setminus S|\geq\frac{\kappa^\circ(f)}{d} \cdot \big(r_f(E)-r_f(S)\big)\geq q\cdot  \big(r_f(E)-r_f(S)\big).
    \]
    Hence, by the packing part of \Cref{lemma:Edmonds}, the matroid $\cM_f$ contains $q$ pairwise disjoint bases. By \Cref{lemma:base_generator}, these bases are generators of $f$.

    For the algorithmic conclusion, we note that $r_f(S)$ can be computed in polynomial time using a value oracle for $f$ by submodular function minimization. The matroid union algorithm then finds a maximum family of pairwise disjoint bases of $\cM_f$; as shown above, we obtain at least $q$ such bases and every such base is a generator of $f$. 
\end{proof}

\section{Sum of matroid rank functions} 
\label{sec:app}

We now derive the matroid-intersection bounds stated in Section~\ref{sec:applications} by specializing our covering and packing results to sums of matroid rank functions. 

\subsection{Covering by common independent sets}

For covering, let $\cM_1,\ldots,\cM_d$ be loopless matroids on $E$, with rank functions $r_1,\dots,r_d$, and set $\chi_{\max}\coloneqq\max_{i\in[d]}\chi(\cM_i)$. The loopless assumption is necessary for covering $E$ by common independent sets.

\begin{lemma}\label{lemma:chicirc_chimax}
    Let $f\coloneqq r_1+\cdots+r_d$. Then, $\chi^\circ(f)\le \chi_{\max}$.
\end{lemma}
\begin{proof}
    Fix a set $T\subseteq E$ with $f(T)>0$. By assumption, the ground set of each $\cM_i$ can be covered by $\chi_{\max}$ independent sets. Each of these independent sets contains at most $r_i(T)$ elements of $\spa_{\cM_i}(T)$, and hence
    \[
        |\spa_{\cM_i}(T)|\leq \chi_{\max} \cdot r_i(T).
    \]
    Since $r_i(e)-r_i(e\,|\,T)=1$ holds precisely when $e\in\spa_{\cM_i}(T)$, we have
    \begin{align*}
        \sum_{e\in E}\big(f(e)-f(e\,|\,T)\big)
        &=\sum_{i=1}^d \sum_{e\in E}\big(r_i(e)-r_i(e\,|\,T)\big)\\
        &=\sum_{i=1}^d |\spa_{\cM_i}(T)|\\
        &\leq \chi_{\max}\cdot \sum_{i=1}^d r_i(T)\\
        &=\chi_{\max}\cdot f(T).
    \end{align*}
    This implies $\chi^\circ(f)\leq\chi_{\max}$. 
\end{proof}

The covering bounds for intersections of matroids now follow directly.

\begin{corollary}\label{cor:mat_cov}
We have that $\chi(\cM_1,\ldots,\cM_d) \leq (2d-1)\cdot \chi_{\max}-(2d-2)$. Moreover, given rank-oracle access to $\cM_1,\ldots,\cM_d$, a covering of $E$ by at most $(4d-2)\cdot \chi_{\max}$ common independent sets can be found in polynomial time.
\end{corollary}
\begin{proof}
    Let $r_i$ be the rank function of $\cM_i$, and set $f\coloneqq r_1+\dots+r_d$. Then $f$ is a $d$-polymatroid. Moreover, $I\in\cI_f$ if and only if $I$ is independent in every $\cM_i$. Indeed, since the matroids are loopless, $f(e)=d$ for every $e\in E$, while $r_i(I)\leq |I|$ for every $i$, so $f(I)=d\cdot |I|=\sum_{e\in I}f(e)$ holds if and only if $r_i(I)=|I|$ for every $i$. It follows from \cref{thm:cover} and Lemma~\ref{lemma:chicirc_chimax} that
    \[
        \chi(f)=\chi(\cM_1,\dots,\cM_d)\leq (2d-1)\cdot \chi^\circ(f)-(2d-2)\le (2d-1)\cdot \chi_{\max}-(2d-2).
    \]
    
    For the algorithmic part, a value oracle for $f$ can be implemented in polynomial time using the rank oracles for the matroids. Applying \cref{thm:algorithm} and Lemma~\ref{lemma:chicirc_chimax} to $f$ therefore gives a covering by at most $(4d-2)\cdot \chi^\circ(f)\le (4d-2)\cdot \chi_{\max}$ common independent sets in polynomial time.
\end{proof}

\subsection{Packing common generators}

For packing, the loopless assumption is not needed. For matroids $\cM_1,\ldots,\cM_d$, set $\kappa_{\min}\coloneqq\min_{i\in[d]}\kappa(\cM_i)$.

\begin{corollary}\label{cor:mat_pac}
We have $\kappa(\cM_1,\ldots,\cM_d)\geq \left\lfloor\kappa_{\min}/d\right\rfloor$. Moreover, given rank-oracle access to $\cM_1,\ldots,\cM_d$, such a family of pairwise disjoint common generators can be found in polynomial time.

\end{corollary}
\begin{proof}
    Let $r_i$ be the rank function of $\cM_i$, and set $f\coloneqq r_1+\dots+r_d$. Then $f$ is a $d$-polymatroid. Moreover, $B\subseteq E$ is a generator of $f$ if and only if it is a generator of each $\cM_i$. Indeed, $r_i(B)\leq r_i(E)$ for every $i$, so $f(B)=f(E)$ holds if and only if $r_i(B)=r_i(E)$ for every $i$.

    We claim that $\kappa^\circ(f)\geq\kappa_{\min}$. To see this, fix a set $T\subseteq E$ with $f(T)<f(E)$. Let $\spa_{\mathcal{M}_i}(T) \coloneqq \{e \in E \colon r_i(e \mid T) = 0\}$ denote the standard matroid closure. By assumption, each $\cM_i$ has $\kappa_{\min}$ pairwise disjoint bases, hence \eqref{eq:baspack} applied to $\spa_{\cM_i}(T)$ gives
    \[
        |E\setminus \spa_{\cM_i}(T)|\geq \kappa_{\min}\cdot \big(r_i(E)-r_i(T)\big).
    \]
    Since $r_i(e\,|\,T)=1$ holds precisely when $e\notin\spa_{\cM_i}(T)$, we have
    \begin{align*}
        \sum_{e\in E}f(e\,|\,T)
        &=\sum_{i=1}^d\sum_{e\in E}r_i(e\,|\,T)\\
        &=\sum_{i=1}^d|E\setminus\spa_{\cM_i}(T)|\\
        &\geq \kappa_{\min}\cdot \sum_{i=1}^d\big(r_i(E)-r_i(T) \big)\\
        &=\kappa_{\min}\cdot \big(f(E)-f(T)\big).
    \end{align*}
    This implies $\kappa^\circ(f)\geq\kappa_{\min}$, and so the result follows from \cref{thm:packing}.

    For the algorithmic part, observe that a value oracle for $f$ can be implemented in polynomial time using the rank oracles for the matroids, and \cref{thm:packing} applies.
\end{proof}

\section*{Acknowledgements and disclosures}

\paragraph{Acknowledgements.}
Siyue Liu would like to thank Wenzheng Li and L\'aszl\'o V\'egh for numerous discussions on the local search algorithm for other problems, which inspired the technique of Section \ref{sec:local_search}. She would also like to thank Stephen Arndt for several helpful discussions on this topic. 
Chandrasekaran and Chekuri were supported in part by NSF grant CCF-2402667. 
Liu and Ravi were supported in part by the Air Force Office of Scientific Research under agreement number FA9550261B210.
The research received support from the HUN-REN--ELTE Egerváry Research Group, the Lendület Programme of the Hungarian Academy of Sciences (LP2021-1/2021), the National Research, Development and Innovation Fund (ADVANCED 150556 and 153096), and the Dynasnet ERC Synergy project (ERC-2018-SYG 810115). 
We thank the 19$^{th}$ Eml\'ekt\'abla Workshop for bringing the authors together.

\paragraph{AI methodology.}
Our initial motivation for considering $d$-polymatroids came from a question in prior work \cite{CCV09} and a recent concrete setting on hypergraphs at the 19$^{th}$ Eml\'ekt\'abla Workshop. 
We first proved Theorem~\ref{thm:packing} on packing (Section~\ref{sec:generators}). This naturally led to the covering question due to the recent work on intersection of $d$ matroids. We came up with the exponential-time $(2d-1)$-approximation algorithm in Section~\ref{sec:local_search} for the covering problem, and also a polynomial-time $O(d^2)$-approximation algorithm adapting techniques in the literature on hypergraph matching, which has been applied to Santa Claus and related problems. We then fed our algorithms to GPT Astra 6 for improvement on the approximation ratio, and it came up with the polynomial-time $(4d-2)$-approximation algorithm in Section~\ref{sec:polytime}. Upon understanding the algorithm, the authors were able to interpret it as a push-relabel algorithm. We asked the AI to take this viewpoint, and it considerably simplified the presentation. 
The algorithm and its analysis were subsequently revised and simplified by the authors. All arguments were independently verified by the authors. The manuscript was written entirely by the authors, who take full responsibility for its content. 




\bibliographystyle{abbrv}
\bibliography{references}

\end{document}